\documentclass[fleqn,usenatbib]{mnras}

\usepackage{newtxtext,newtxmath}

\usepackage[T1]{fontenc}

\DeclareRobustCommand{\VAN}[3]{#2}
\let\VANthebibliography\thebibliography
\def\thebibliography{\DeclareRobustCommand{\VAN}[3]{##3}\VANthebibliography}

\usepackage{graphicx}	
\usepackage{amsmath}	
\usepackage{xspace}
\usepackage{pdflscape}
\usepackage{bigfoot}
\usepackage{xcolor} 

\usepackage{scalerel}
\usepackage{tikz}
\usetikzlibrary{svg.path}

\definecolor{orcidlogocol}{HTML}{A6CE39}
\tikzset{
  orcidlogo/.pic={
    \fill[orcidlogocol] svg{M256,128c0,70.7-57.3,128-128,128C57.3,256,0,198.7,0,128C0,57.3,57.3,0,128,0C198.7,0,256,57.3,256,128z};
    \fill[white] svg{M86.3,186.2H70.9V79.1h15.4v48.4V186.2z}
                 svg{M108.9,79.1h41.6c39.6,0,57,28.3,57,53.6c0,27.5-21.5,53.6-56.8,53.6h-41.8V79.1z M124.3,172.4h24.5c34.9,0,42.9-26.5,42.9-39.7c0-21.5-13.7-39.7-43.7-39.7h-23.7V172.4z}
                 svg{M88.7,56.8c0,5.5-4.5,10.1-10.1,10.1c-5.6,0-10.1-4.6-10.1-10.1c0-5.6,4.5-10.1,10.1-10.1C84.2,46.7,88.7,51.3,88.7,56.8z};
  }
}

\newcommand\orcid[1]{\href{https://orcid.org/#1}{\mbox{\scalerel*{
\begin{tikzpicture}[yscale=-1,transform shape]
\pic{orcidlogo};
\end{tikzpicture}
}{|}}}}

\newcommand{\eve}{\texttt{EVEREST 2.0}\xspace}
\newcommand{\gaia}{\textit{Gaia}\xspace}
\newcommand{\ktwo}{\textit{K2}\xspace}
\newcommand{\tfaw}{\texttt{TFAW}\xspace}
\newcommand{\tls}{\texttt{TLS}\xspace}
\newcommand{\tri}{\texttt{TRICERATOPS}\xspace}

\newcommand{\feh}{\ensuremath{[\mbox{Fe}/\mbox{H}]}\xspace}
\newcommand{\teff}{\ensuremath{T_{\mathrm{eff}}}\xspace}  
\newcommand{\logg}{\ensuremath{\log g}\xspace}

\title[TFAW survey III]{TFAW survey III: EPIC~212700926, a co-orbital candidate system from \ktwo}

\author[del Ser et al.]{D.~del Ser\orcid{0000-0001-6776-3211},$^{1,2,3}$\thanks{E-mail: danieldelser@icc.ub.edu}
R.~Mart{\'i}nez,$^{2}$
O.~Fors\orcid{0000-0002-4227-9308},$^{2,3}$
C.~Ziegler\orcid{0000-0002-0619-7639},$^{4}$
J.~Ou\orcid{0000-0002-8439-7767},$^{5}$
R.~Riddle\orcid{0000-0002-0387-370X},$^{6}$
C.~Baranec\orcid{0000-0002-1917-9157}$^{5}$
\\
$^{1}$Observatori Fabra, Reial Acad{\`e}mia de Ci{\`e}ncies i Arts de Barcelona, Rambla dels Estudis, 115, E-08002 Barcelona, Spain\\
$^{2}$Dept. de F{\'i}sica Qu{\`a}ntica i Astrof{\'i}sica, Institut de Ci{\`e}ncies del Cosmos (ICCUB), Universitat de Barcelona, IEEC-UB, Mart\'{\i} i Franqu{\`e}s 1, E-08028 Barcelona, Spain\\
$^{3}$Institut d'Estudis Espacials de Catalunya (IEEC), Edifici RDIT, Campus UPC, 08860 Castelldefels (Barcelona), Spain\\
$^{4}$Department of Physics, Engineering and Astronomy, Stephen F. Austin State University, 1936 North St, Nacogdoches, TX 75962, USA\\
$^{5}$Institute for Astronomy, University of Hawai`i at M\={a}noa, Hilo, HI 96720, USA\\
$^{6}$Division of Physics, Mathematics, and Astronomy, California Institute of Technology, Pasadena, CA 91125, USA
}

\date{Accepted XXX. Received YYY; in original form ZZZ}

\pubyear{\the\year{}}

\begin{document}
\label{firstpage}
\pagerange{\pageref{firstpage}-\pageref{lastpage}}
\maketitle

\begin{abstract}
We present the detection and vetting of two candidate sub-Neptunes in a co-orbital configuration around EPIC~212700926. The planets, EPIC~212700926.01 and EPIC~212700926.02, have nearly identical periods of $P_b=9.4883\pm0.0003$~d and $P_c=9.4835\pm0.0002$~d ($|P_{\rm b}-P_{\rm c}| = 0.0048\pm0.0005~d$), radii of $R_{\rm p,b}=2.8933^{+0.1147}_{-0.1167}\,R_\oplus$ and $R_{\rm p,c}=3.2528^{+0.1194}_{-0.1230}\,R_\oplus$. Their phase separation is $174.96^\circ$, placing the pair near opposition rather than in the classical L4/L5 Trojan points. Standard photometric and astrometric vetting disfavors several common false-positive scenarios. Dynamically, if the two signals were interpreted as two normal planets on two separate nearby orbits, the system would be dynamically implausible, with a mutual-Hill separation of only $\Delta\simeq0.011$, but is compatible with a near-opposition 1:1 co-orbital configuration. The estimated masses satisfy the Gascheau-Routh co-orbital stability criterion, and numerical co-orbital tests show that near-opposition, horseshoe-like configurations can remain coherent over the simulated baseline. TTV forecasts predict large, coherent, anti-correlated timing variations so long-baseline observations should reveal large anti-correlated transit-timing variations, while RV/Trojan phase-offset diagnostics are expected to have reduced sensitivity for a near-opposition configuration. We conclude that the EPIC~212700926 system is the first robust near-opposition horseshoe-like co-orbital candidate pair, requiring future TTV-aware photometric and phase-aware RV follow-up for confirmation.
\end{abstract}

\begin{keywords}
celestial mechanics -- planetary systems -- planets and satellites: detection -- planets and satellites: dynamical evolution and stability -- techniques: photometric -- methods: data analysis
\end{keywords}



\section{Introduction}

\label{sec:intro}

The discovery of planets beyond the Solar System has transformed our understanding of planetary formation, evolution, and dynamical diversity. Since the first confirmed detections of exoplanets around main-sequence stars, more than $5900$ exoplanets have been confirmed, primarily through transit photometry and radial velocity (RV) measurements, with additional contributions from microlensing, direct imaging, astrometry, and timing techniques \citep{Charbonneau2000,Borucki2010,Christiansen2025}. These discoveries have revealed that planetary systems exhibit a wide range of radii, masses, compositions, orbital separations, host-star environments, and dynamical architectures.

The \emph{Kepler} mission provided the first large, homogeneous statistical view of transiting exoplanets, but after the failure of two reaction wheels the spacecraft was repurposed into the \ktwo mission \citep{Howell2014} which became operational in 2014. Although \ktwo extended the scientific legacy of \emph{Kepler}, the reduced pointing stability introduced strong roll-dependent systematics into the light curves \citep{Vanderburg2014,Luger2018}. Consequently, improvements in detrending, systematics correction, and transit-search methods have been essential for maximizing the planet yield from the \ktwo data set.

The \tfaw survey was developed to further improve the detectability of small planets in \ktwo data by applying a wavelet-based detrending and denoising algorithm to \eve-corrected light curves \citep{delSer2018}. The \tfaw algorithm was designed to improve photometric precision and planet detection and characterization. This approach enabled the recovery and validation of small planets that were not identified in previous searches, including sub-Neptune-sized candidates around late-type stars \citep{delSer2018,delSer2020,delSer2023}. The survey combines \eve light curves, \tfaw detrending, \tls transit searches \citep{Hippke2019}, and dedicated vetting procedures, making it well suited to the identification of low-SNR transiting systems that may have been missed by earlier surveys.

In this work we use the \tfaw framework to study EPIC~212700926, a \ktwo target in which two strong transit-like periodic signals are detected with nearly identical orbital periods and similar depths. The two signals, designated EPIC~212700926.01 and EPIC~212700926.02, have a near-opposition phase separation of approximately $175^\circ$. Such an architecture is difficult to interpret as an ordinary adjacent pair of non-resonant planets. However, the configuration is naturally suggestive of a possible 1:1 mean-motion resonance, or co-orbital architecture. We combine the \tfaw photometric analysis, general vetting tests, and dedicated co-orbital dynamical tests to evaluate whether the system is compatible with a real near-opposition horseshoe-like co-orbital pair. In Section~\ref{sec:coorbital_config}, we summarize the principal dynamical states, formation pathways, stability conditions, and observational signatures of co-orbital systems. Section~\ref{sec:data} describes the \ktwo photometry, stellar characterization, astrometric information, archival imaging, and high-angular-resolution observations used in this work. Section~\ref{sec:tfaw} presents the \tfaw processing and transit-search methodology, while Section~\ref{sec:methods_vetting} describes the transit modelling, photometric and spatial vetting, probabilistic false-positive assessment, and eclipsing-binary tests. The dedicated dynamical analysis of the possible 1:1 configuration, including the co-orbital geometry, mass estimates, stability calculations, transit-timing forecasts, and synthetic radial-velocity diagnostics, is presented in Section~\ref{sec:coorbital_analysis}. Finally, we report the photometric, vetting, and dynamical results of our co-orbital candidate in Section~\ref{sec:results}.

\section{Co-orbital configurations}
\label{sec:coorbital_config}

A key conclusion from exoplanet population studies is that planetary systems frequently exhibit dynamically structured architectures. Compact multi-planet systems, resonant chains, near-resonant pairs, and systems with strong transit-timing variations (TTVs) are now known to be common outcomes of planet formation and migration \citep{Lissauer2011,Fabrycky2014,Gillon2017,Leleu2021a}. Mean-motion resonances occur when the orbital periods of two or more bodies are close to ratios of small integers. In such configurations, repeated gravitational perturbations occur at nearly the same orbital phases, allowing angular momentum and energy to be exchanged coherently over long timescales. Depending on the system parameters, resonances can either destabilize planetary systems or protect them from close encounters by imposing phase relationships that maintain long-term orbital order \citep{Murray1999}.

Stable resonant configurations are observed both in the Solar System and in extrasolar planetary systems. Examples in the Solar System include the Laplace 1:2:4 resonance among Io, Europa, and Ganymede, and the 3:2 resonance between Neptune and Pluto \citep{Murray1999}. Extrasolar systems also exhibit resonant and near-resonant architectures, including compact multi-planet resonant chains such as TRAPPIST-1 and TOI-178 \citep{Gillon2017,Leleu2021a}. These systems provide important constraints on disk migration, tidal evolution, and the long-term stability of compact planetary architectures.

Among resonant configurations, the 1:1 mean-motion resonance is especially interesting. In this configuration, two or more bodies share the same mean orbital period around a central object and are therefore referred to as co-orbitals. Co-orbital systems can occupy several distinct dynamical states. In tadpole configurations, bodies librate around the triangular Lagrange points L4 or L5, approximately $60^\circ$ ahead of or behind the primary body. In horseshoe configurations, the resonant angle spans a much wider range, and the bodies avoid close encounters by exchanging orbital energy as they approach one another in the co-rotating frame \citep{Dermott1981,Murray1999,Nauenberg2002,Cuk2012,Robutel2013,Niederman2020,Raymond2023a}. In addition, quasi-satellite and eccentric 1:1 configurations are possible in broader regions of co-orbital phase space \citep{Giuppone2010,Pousse2017,Leleu2018}. The distinction between these states is important observationally because tadpole, horseshoe, and quasi-satellite configurations can generate different transit timing, RV, and phase-domain signatures.

Co-orbital motion is well established in the Solar System among minor bodies and satellites. Jupiter's Trojan asteroids librate around the L4 and L5 Lagrange points (tadpole configuration), while Saturn's moons Janus and Epimetheus follow a horseshoe configuration. These moons have very similar orbital radii and exchange orbital energy during repeated encounters, causing each body to swap between the inner and outer orbit approximately every four years \citep{Dermott1981,Lissauer1985,Murray1999,Robutel2011}.

Although not yet observationally confirmed, co-orbital exoplanets are also theoretically plausible from a theoretical and numerical work perspective and expected to span multiple 1:1 resonant architectures, from classical Trojan/tadpole configurations to horseshoe, eccentric, and multi-planet co-orbital states \citep{Laughlin2002,Nauenberg2002,Robutel2013,Giuppone2010,Leleu2015,Raymond2023a,Robutel2024}. Formation and long-term survival studies further indicate that co-orbital planets can be produced or maintained during migration, eccentricity damping, and disc evolution \citep{Beauge2007,Cresswell2006,Cresswell2009,Pierens2014,Leleu2019b}. Late-stage dynamical evolution may also generate, reshape, or destroy co-orbital systems \citep{Poon2020,Raymond2023b}, while tidal evolution can modify or destabilize close-in co-orbitals, particularly at short orbital periods \citep{Rodriguez2013,Couturier2021,Couturier2022}.
 
The long-term stability of a co-orbital pair is governed by the resonant evolution of the relative mean longitude,
\begin{equation}
\zeta = \lambda_1 - \lambda_2,
\end{equation}
where $\lambda_1$ and $\lambda_2$ are the mean longitudes of the two co-orbitals. Different co-orbital regimes correspond to different behaviours of $\zeta$: tadpole orbits librate around either L4 or L5, while horseshoe orbits encompass L3 and both triangular equilibria, avoiding close encounters through phase-protected reversals in the co-rotating frame \citep{Murray1999,Dermott1981,Giuppone2010,Cuk2012,Raymond2023b,Robutel2024}. In the circular restricted three-body problem, L1, L2, and L3 are unstable, whereas L4 and L5 can be stable for sufficiently small mass ratios \citep{Murray1999}. A useful first-order stability condition for the triangular Lagrange solution is the Gascheau-Routh criterion, which in the stellar-mass-dominated limit can be approximated as
\begin{equation}
\mu =
\frac{m_1+m_2}{M_\star}
\lesssim
\frac{1}{27},
\label{eq:gascheau_simple}
\end{equation}
where $m_1$ and $m_2$ are the co-orbital masses and $M_\star$ is the stellar mass \citep{Gascheau1843,Murray1999}. This condition provides a useful mass-sum stability check, but it does not guarantee stability for tadpole or horseshoe motion.

A complementary scale is the mutual Hill radius \citep{Gladman1993},
\begin{equation}
R_{\rm H,m} =
\frac{a_1+a_2}{2}
\left(
\frac{m_1+m_2}{3M_\star}
\right)^{1/3},
\label{eq:mutual_hill}
\end{equation}
where $a_1$ and $a_2$ are the semimajor axes. For ordinary adjacent, non-resonant, low-eccentricity planets, long-term Hill stability \citep{Marchal1982,Gladman1993} is commonly associated with, 
\begin{equation}
\Delta =
\frac{|a_2-a_1|}{R_{\rm H,m}}
>
2\sqrt{3}.
\label{eq:hill_stability}
\end{equation}
However, because co-orbital planets have $a_1\simeq a_2$ by definition, Eq.~\ref{eq:hill_stability} is not a stability requirement for the resonant configuration itself \citep{Murray1999,Robutel2024}. Instead, it is a useful test showing that a near-1:1 pair cannot generally be interpreted as an ordinary adjacent non-resonant system. For horseshoe co-orbitals, the relevant quantity is the minimum planet-planet separation during the resonant cycle. Close approaches within only a few mutual Hill radii, particularly below roughly $4$-$5\,R_{\rm H,m}$, can be destabilizing. In contrast, wider phase-protected encounters may remain stable over long timescales \citep{Cuk2012,Raymond2023b}. Thus, a near-1:1 configuration may be dynamically implausible as an ordinary adjacent pair, yet remain viable as a co-orbital system if the resonant motion prevents close encounters.

Observationally, co-orbital planets are challenging. A co-orbital companion may be photometrically weak in optical wavelengths, hidden by limited SNR, or difficult to distinguish from another nearby-period transit signal. In addition, co-orbital planets can produce RV signals that are degenerate with a single planet, particularly in low-eccentricity configurations or for unfavourable phase separations \citep{Laughlin2002,Madhusudhan2009,Giuppone2012,Janson2013,Leleu2015,Hippke2015}. The $\mathcal{T}\kern-0.12em\mathcal{R}\kern-0.12em\mathcal{O}\kern-0.12em\mathcal{Y}$ project developed methods to search for co-orbital companions using a combination of RVs, transit ephemerides, and the $\alpha$ parameter \citep{LilloBox2018a,LilloBox2018b,Balsalobre-Ruza2024}. However, the sensitivity of the $\alpha$ test strongly depends on the resonant angle. Classical L4/L5 companions can produce a strong $\alpha$ signal, while near-opposition horseshoe-like configurations can produce a much weaker instantaneous $\alpha$ even for comparable masses. Transit-timing variations provide one of the most important observational signatures of co-orbital planets. A Trojan or horseshoe companion can perturb the timing of transits even if the photometric signal is otherwise difficult to disentangle \citep{Ford2006,Ford2007,Haghighipour2013,Vokrouhlicky2014}. In horseshoe configurations, the exchange of orbital energy can generate large, correlated, and often anti-correlated TTVs. These timing signals may be detectable with a sufficient baseline, but can also bias standard periodic transit searches because the transit sequence is no longer strictly periodic \citep{Leleu2021b,Leleu2022}.

\section{Data and Observations}
\label{sec:data}

\subsection{\ktwo photometry}
\label{subsec:k2phot}

The photometric analysis of EPIC~212700926 is based on the \ktwo long-cadence light curve analyzed by the \eve pipeline. The \eve photometry includes corrections based on Pixel Level Decorrelation (PLD; \citealt{Deming2015}) and a single co-trending basis vector (CBV), which are used to reduce the effects of intra- and interpixel sensitivity variations characteristic of \ktwo observations. We also smooth the light curve with a 2-day, quadratic Savitsky-Golay filter to remove long-period variabilities or trends. We process the smoothed \eve light curve with \tfaw (see Section \ref{sec:tfaw}) \citep{delSer2018}. Finally, we retrieve the \ktwo Target Pixel File (TPF) and the \eve aperture mask for EPIC~212700926, allowing us to inspect the pixel-level data and to carry out aperture, contamination, and centroid tests.

\subsection{Stellar characterization}
\label{subsec:stellar}

An accurate characterization of the host star is essential for deriving reliable planetary parameters and for assessing possible astrophysical false-positive scenarios. For EPIC~212700926, there are no reliable stellar parameters either from the EPIC catalog \citep{Huber2017} or the updated ones from \cite{Hardegree2020}. We therefore adopt as our baseline stellar parameters for the \teff, \logg, \feh, and as stellar mass those from SHBoost \citep{Khalatyan2024}, combined with the \gaia DR3 \citep{GaiaCollaboration2023} stellar radius. We also use \gaia astrometry to provide the source position, parallax, and proper motion. Distance constraints are taken from the \gaia-based estimates of \citet{Bailer-Jones2021}. The stellar limb-darkening coefficients adopted in the transit modelling are interpolated from the tables of \citet{Claret2018} using the SHBoost-based stellar parameters.

In addition, EPIC~212700926 has an available LAMOST DR11 spectrum \citep{Cui2012}, which we use as an independent spectroscopic check. The spectrum allows a qualitative assessment of the target spectral type and to search for obvious signs of binarity or a bright unresolved stellar companion. The detailed interpretation of the stellar properties of EPIC~212700926, including the information provided by the LAMOST spectrum, is presented in Section~\ref{subsec:epic212700926}.

\subsection{\gaia DR3 photometry and astrometry}
\label{subsec:gaia}

We use \gaia DR3 astrometry to identify resolved sources in the vicinity of EPIC~212700926 and to assess possible contamination within the \eve photometric aperture. This check is important because unresolved or nearby stars can dilute the observed transit depths or, in the case of eclipsing binaries (EBs), mimic planetary transit-like signals \citep{Evans2016}. All resolved \gaia DR3 sources near the target are overplotted on the \ktwo TPF image and are considered as part of the vetting analysis. In addition to the search for resolved neighboring sources, we inspect the \gaia DR3 astrometric-quality indicators of EPIC~212700926 and any other nearby star to look for indirect evidence of potential contamination from unresolved sources. In particular, we consider the Goodness of Fit in the Along-Scan direction, \verb|GOF_AL|, the astrometric excess-noise significance, \verb|D|, and the Renormalised Unit Weight Error, \verb|RUWE| \citep{Penoyre2022}. Following the results in \cite{delSer2023}, we consider that stars with \verb|RUWE|>1.4, \verb|D|>5 and \verb|GOF_AL|>20 may be indicative of unresolved binarity or other astrometric systematics.

\subsection{Archival Imaging}
\label{subsec:archival}

To investigate possible contamination from field stars, we compare archival and recent images of the EPIC~212700926 field. Following the procedure of \citet{deLeon2021}, we retrieve POSS-I images from the STScI Digitized Sky Survey (DSS)\footnote{\url{https://archive.stsci.edu/cgi-bin/dss_form}}, obtained in the 1950s, and compare them with Pan-STARRS DR2 cutouts\footnote{\url{https://ps1images.stsci.edu/cgi-bin/ps1cutouts}}, acquired between 2012 and 2014, and with the corresponding \ktwo TPF. These data are used to inspect the local field at different epochs and to assess whether a foreground or background source could fall within the \ktwo aperture and contribute to, dilute, or mimic the transit-like signals observed in EPIC~212700926.

\subsection{Adaptive Optics imaging}
\label{subsec:AO}

We obtained high-angular-resolution adaptive-optics (AO) imaging of EPIC~212700926 with Robo-AO-2, the next-generation robotic laser AO system installed on the University of Hawaii 2.2-m telescope on Maunakea \citep{Baranec2024}. We obtained three sets of 3-minute AO observations of EPIC~212700926 in May 2026 using the Visible Imaging Camera (VIC) and the Longpass 600 nm filter. The final contrast curve provides useful high-angular-resolution constraints on the presence of nearby sources (see \citealt{Jensen-Clem2018} for information on data reduction and contrast curve calculation). The data reach a contrast of approximately $\Delta m \simeq 4$ mag at separations of $\sim0.4\arcsec$, improving to $\Delta m \simeq 5$-$5.5$ mag beyond $\sim0.55\arcsec$. See Section \ref{subsec:results_transit_vetting} for a full discussion on relatively bright stellar companions or background sources for EPIC~212700926. 

\section{Methods: \tfaw and period search}
\label{sec:tfaw}

We analyse the \eve photometry of EPIC~212700926 using 2,944 epochs and the \tfaw algorithm \citep{delSer2018}, a wavelet-based detrending and denoising method designed to reconstruct the underlying astrophysical signal without imposing an \textit{a priori} model for its shape. \tfaw combines the denoising capabilities of the Stationary Wavelet Transform (SWT) with the trend-filtering approach of the Trend Filtering Algorithm (\texttt{TFA}; \citealt{Kovacs2005}). In brief, a set of reference stars is first used to remove common instrumental trends and systematics from the target light curve. The detrended signal is then decomposed with the SWT to estimate the underlying noise-free contribution, identify and remove outliers, and suppress high-frequency noise. The light curve is subsequently searched for significant periodic signals, and, when such a signal is detected, the phase-folded light curve is iteratively reconstructed and denoised to preserve the astrophysical variability while improving the photometric precision.

For the transit search we use \tls \citep{Hippke2019}. Unlike box-shaped searches such as \texttt{BLS} \citep{Kovacs2002}, \tls uses physically motivated transit templates that include the effects of ingress, egress, and stellar limb darkening, making it particularly well suited to the detection of shallow transits from small planets. A candidate period is considered significant when its peak in the \tls power spectrum is above the adopted signal-detection-efficiency (SDE) threshold of 9.0 (i.e false-positive rate $<$10$^{-4}$). The use of \tfaw-corrected light curves combined with \tls has been shown to improve the detection efficiency of small transit-like signals in \ktwo photometry, especially for faint targets \citep{delSer2020}. For the specific case of EPIC~212700926, although the two candidate signals were detected using the standard \tfaw-\tls implementation, given the near 1:1 resonance nature of the system, we did another run using \tls validated feature of oversampling to increase the density of trial orbital periods. We chose an oversampling factor of 10 to improve the detection of the two periods and obtain better priors for the MCMC transit modelling (see Section \ref{subsec:methods_mcmc}).

As an independent check on the detected signals, we also run the Cambridge Exoplanet Transit Recovery Algorithm (\texttt{CETRA})\footnote{\url{https://github.com/leigh2/cetra}} \citep{Smith2025} on both the original \eve light curve and the \tfaw-corrected photometry. \texttt{CETRA} is a fast transit-search algorithm that first searches for transit-like events in linear time space and then phase-folds the signal to identify periodic transit candidates using physically motivated transit models.

\section{Methods: vetting}
\label{sec:methods_vetting}

We follow a transit-search, vetting, and false-positive assessment strategy similar to the procedure described in \citet{Heller2019} and to the \tfaw survey vetting framework presented in \citet{delSer2023}, but adapted to the particular planetary configuration of EPIC~212700926. Our vetting procedure can be summarized as follows: 
(1) We visually inspect the \eve and \tfaw-corrected light curves and verify that the detected events have transit-like morphologies. 
(2) We compare the detections in the original \eve photometry and in the \tfaw-corrected light curve to ensure that the signals are not introduced by the \tfaw detrending and denoising procedure. We also rule out that no other light curve in the same CCD module presents transit-like features with similar periods and transit epochs as the candidates. 
(3) We construct a combined multi-candidate \tfaw light curve that preserves the candidate-specific transit reconstructions for both signals.
(4) We adopt the \eve aperture for all pixel-level vetting tests and propagate a consistent set of candidate parameters. These parameters include the orbital period, reference epoch, transit duration, depth, radius ratio, scaled semi-major axis, inclination, impact parameter, and limb-darkening coefficients obtained from the MCMC transit-modelling configuration and posterior-summary products (see Section~\ref{subsec:methods_mcmc}).
(5) We test the internal consistency of the transit signals through ephemeris-specific null-depth measurements, aperture-depth consistency, stellar-density and common-host consistency checks.
(6) We evaluate spatial and contamination scenarios using \ktwo TPF centroid analysis, \gaia DR3 neighbour and astrometric-quality information, stellar blending and dilution tests, and high-resolution imaging constraints.
(7) We quantify residual false-positive scenarios with independent vetting tools, including \texttt{EDI-Vetter Unplugged}\footnote{\url{https://github.com/jonzink/EDI_Vetter_unplugged}} \citep{Zink2020,Zink2021}, \texttt{Exovetter}\footnote{\url{https://github.com/spacetelescope/exovetter}} \citep{Dallas2024}, \tri\footnote{\url{https://triceratops.readthedocs.io/en/latest/index.html#}} \citep{Giacalone2021} with TRILEGAL \citep{Girardi2005}, and comparisons against \texttt{PHOEBE}-\footnote{\url{https://phoebe-project.org/}} \citep{Conroy2020} and \texttt{BATMAN}-based\footnote{\url{https://lkreidberg.github.io/batman/docs/html/index.html}} \citep{Kreidberg2015} false-positive scenarios.

\subsection{Combined multi-candidate light curve}
\label{subsec:methods_vetting_combined_lc}

Given that the two signals in EPIC~212700926 have nearly equal periods but occur at different orbital phases, we construct a combined \tfaw-corrected light curve for the vetting analysis. This procedure preserves the candidate-specific transit reconstructions from the original \tfaw analysis and prevents the depth or shape of one signal from being suppressed when using the reconstruction optimized for the other.

For each candidate, we define a transit window using their $T_{0}$, $P$ and duration. The combined light curve is then built from a reference \tfaw-corrected light curve. Cadences within each candidate-specific transit window are replaced by the corresponding candidate-specific reconstruction \tfaw. Cadences outside all candidate transit windows retain the reference flux. The resulting combined light curve is used as input for all the other vetting tests as well as for the MCMC transit modelling.

\subsection{MCMC transit modelling}
\label{subsec:methods_mcmc}

We use the probabilistic Keplerian orbit model provided by the \texttt{exoplanet} package \citep{Foreman-Mackey2021}, and a quadratic limb-darkening law as parametrized by \citet{Kipping2013}. To account for residual correlated variability and instrumental systematics not removed by \tfaw, we include a Gaussian-process (GP) noise model using \texttt{celerite2} \citep{Foreman-Mackey2018} consisting of a Matérn 3/2 kernel plus a jitter or "white" noise term.

We fit both transit-like signals simultaneously, assuming circular orbits. For each candidate, the fitted parameters are the transit epoch \(T_0\), orbital period \(P\), semi-major axis \(a\), planetary radius \(R_{\rm p}\), and inclination \(i\). We also include the stellar radius, a constant light-curve baseline, a white-noise term, and Gaussian-process hyperparameters as model parameters. The stellar radius is constrained with a bounded normal prior centred on the adopted \gaia DR3 value, and the limb-darkening coefficients are fixed to the values interpolated from \citet{Claret2018} (see Section \ref{subsec:stellar}).

The posterior distribution is sampled with \texttt{PyMC3} \citep{Salvatier2016} using 100 walkers, 10,000 iterations and 2,000 burn-in iterations to ensure that each walker runs for more than 50 auto-correlation times \citep{Foreman-Mackey2013}, and set a target acceptance probability of 0.95. We inspect the MCMC chains, posterior distributions, phase-folded models, and residuals to verify that the fit is well behaved. The posterior 50\% quantiles and their upper and lower errors computed from the 25\% and 75\% quantiles are adopted as the final transit parameters.

\subsection{Null-depth, aperture-depth and common-host consistency tests}
\label{subsec:methods_vetting_target}

We perform an ephemeris-specific null-depth test to verify that each measured transit depth is uniquely associated with its adopted period and epoch, rather than with generic residual structure in the detrended light curve. This empirical procedure is analogous in spirit to \emph{Kepler}/TESS false-alarm and signal-uniqueness tests, including bootstrap-based false-alarm estimates, model-shift searches for competing events at other phases, and data-driven null-signal templates \citep{Thompson2018,Kunimoto2025,Robnik2026}. For each candidate, we shift the transit windows to a set of non-transit phases while keeping the same duration and local-baseline definition used for the true ephemeris. We then re-measure the apparent depth at each shifted ephemeris and compare the resulting null-depth distribution with the depth measured at the candidate ephemeris. This test provides an empirical estimate of how often transit-like depths of comparable amplitude could be produced by residual correlated noise, imperfect detrending, or recurring non-transit artefacts. We summarize the comparison using both an empirical false-alarm probability and a robust null-depth significance. The detailed definitions of the shifted-depth measurements and null-depth statistics are given in Appendix~\ref{app:null_depth_test}.

We also perform an aperture-depth consistency test to assess whether the measured transit depths are stable under changes in the \eve aperture. This test is motivated by the relatively large \ktwo pixel scale (3.98$\arcsec$) and by the possibility that nearby or unresolved sources within the photometric aperture may dilute, mimic or modify the observed transit depths \citep{Daemgen2009,Livingston2018}. In addition, \eve light curves can still be affected by pointing drift and roll-dependent systematics, making aperture-dependent checks a useful complement to centroid and difference-image tests \citep{Vanderburg2014,Luger2018}.

We construct a grid of test apertures, including the \ktwo pipeline aperture, an all-pixel aperture, dilated, smaller and shifted versions of the \eve aperture, peak-pixel apertures, and apertures motivated by the difference-image peaks (see Section \ref{subsec:methods_vetting_contamination}). For each custom aperture, the light curve is re-extracted from the \ktwo TPF and corrected using the \eve PLD-correction, smoothed using the quadratic Savitsky-Golay filter and undergoes the \tfaw reconstruction. For each aperture and candidate, the transit depth is measured from the corresponding \tfaw reconstructed light curve using the same local in-transit and out-of-transit window definitions adopted for the empirical null-depth analysis. We use the candidate ephemerides to mask the transits prior to the PLD-correction to avoid overfitting or suppressing the transit signal and to test the stability of the measured signal depth for the given ephemerides.

Consistent positive depths across apertures support the interpretation that the signals are not produced by a single bad pixel or by an obviously aperture-specific contaminant. Very small, single-pixel-dominated, or difference-image-only apertures are interpreted cautiously because they can be strongly affected by pixel-level noise, imperfect PLD correction, or local background structure.

Finally, following \citet{Kipping2014}, we compare the stellar densities implied by the MCMC transit geometries with the density obtained from the catalogued stellar mass and radius (see Appendix~\ref{app:transit_density_formulae}). In this comparison we use the fitted orbital distance, stellar radius, and orbital inclination to compute $a/R_\star$, the impact parameter, and the corresponding circular-orbit stellar density. We also check that the measured transit durations and impact parameters are compatible with physically allowed transit geometries for the adopted host star. For multi-candidate systems, we verify whether all candidates imply mutually consistent stellar densities and duration constraints. Agreement between these quantities supports a common-host interpretation, while significant discrepancies could indicate blending, eccentricity, incorrect stellar parameters, or an astrophysical false-positive scenario.

\subsection{Centroid, stellar blending and dilution tests}
\label{subsec:methods_vetting_contamination}

The centroid test, i.e. measuring changes in the target photocentre during transit, is a useful tool to distinguish bona fide planetary candidates from background or blended transiting sources \citep{Batalha2010,Bryson2013}. In the case of \ktwo, the spacecraft continuously and slightly rotated out of position and then was readjusted to its original pointing, this resulted in increased correlated noise on timescales similar to transit durations \citep{Vanderburg2014,Howell2014}. Although some algorithms such as \eve reduce these effects, unresolved or nearby EBs within the photometric aperture can still produce transit-like signals.

We use the Python-based \texttt{vetting} package \citep{Hedges2021} to run our centroid calculation test. We use the MCMC-derived periods, epochs, and durations, the estimated transit depths, the \ktwo TPF and the \eve aperture as input. It returns two distributions of centroids (in-transit and out-of-transit), a p-value corresponding to the likelihood that they are both drawn from the same underlying distribution, and the maximum angular separation at which a background eclipsing source can be ruled out as the origin of the signal.

We also quantify the photometric dilution expected from nearby resolved sources from \gaia DR3. We assume that the depths in the \gaia bandpass are of the same order as in the \emph{Kepler} one (both filters are centered approximately at the same wavelength, and have similar bandwidths). We define the dilution fraction as $\gamma = 1+10^{0.4\Delta m}$ where $\Delta m$ denotes the magnitude difference between the fainter contaminating star and the target. The relationship between the observed transit depth ($\delta '$) and the true transit depth ($\delta$) is then given by $\delta ' = \gamma^{-1} \delta$. Following the notation in \citet{Castro-Gonzalez2021} and \citet{deLeon2021}, we compute the dilution factors $\gamma_{pri}$ and $\gamma_{sec}$ considering that the transiting signal comes from the target (primary) star or from a nearby (secondary) star with transit depths $\delta_{pri}$, and $\delta_{sec}$ respectively. Faint EBs, when blended, can have their eclipses diluted to depths similar to planetary transit ones. Thus, contaminant scenarios requiring ($\delta '>\gamma_{\rm sec}^{-1}$) would imply an eclipse deeper than 100\% and are therefore physically disfavoured.

\subsection{External vetters and probabilistic false-positive assessment}
\label{subsec:methods_vetters}

Statistical validation of transiting signals is challenging because several astrophysical false-positive scenarios can reproduce planet-like light curves. To reduce the risk of relying on a single test, we combine rule-based vetting tools, which search for specific false-positive signatures, with a probabilistic assessment of astrophysical false-positive scenarios.

As external vetters, we run both \texttt{EDI-Vetter Unplugged} \citep{Zink2020,Zink2021} and \texttt{Exovetter} \citep{Dallas2024}. \texttt{EDI-Vetter Unplugged} uses the adopted ephemerides, durations, depths, radius ratios, impact parameters, limb-darkening coefficients, Gaia-based contamination information, and fixed \eve aperture to test for common false-positive indicators, including transit outliers, individual-transit anomalies, odd/even differences, secondary eclipses, phase-coverage problems, period aliases, duration limits, uniqueness, and flux contamination. \texttt{Exovetter} provides an additional set of \emph{Kepler}, \ktwo, and TESS tests, including \texttt{ModShift}, \texttt{LPP}, odd/even depth comparisons, transit phase coverage, SWEET, \texttt{VizTransits}, \texttt{LeoTransitEvents}, and an independent centroid cross-check. These tests are used to identify possible eclipsing-binary scenarios, secondary events, harmonic or alias periods, event-dominated detections, and transit-shape inconsistencies.

We estimate astrophysical false-positive probabilities with \tri \citep{Giacalone2020,Giacalone2021}. \tri evaluates a set of planet and false-positive scenarios using the phase-folded light curve, stellar parameters, photometric aperture, nearby-source information, high-angular-resolution imaging constraints, and priors on stellar populations, planet occurrence, and stellar multiplicity. The background stellar population is modelled with TRILEGAL \citep{Girardi2005}. For each signal, \tri reports the false-positive probability, FPP, and the nearby false-positive probability, NFPP, which quantifies the probability that the observed signal originates from a resolved nearby source.

For multi-candidate systems, we account for the lower probability of multiple independent false positives by applying a multiplicity correction to the FPPs \textcolor{red}{\citep{Lissauer2012}}. We use the computed correction factors for the \ktwo mission of $\sim$28, and $\sim$40, for systems with two and three or more planets, respectively, obtained by \citet{Castro-Gonzalez2020} based on candidates from several \ktwo campaigns. These multiplicity-corrected FPPs are reported for completeness, but are not used as support for the co-orbital interpretation because co-orbital architectures fall outside the population used to calibrate the multiplicity boost.

\subsection{Eclipsing-binary tests}
\label{subsec:methods_eb_tests}

The vetting tests described above assess whether each periodic transit-like candidate is morphologically consistent with a planetary transit, spatially consistent with the target, and compatible with the adopted stellar and photometric constraints. The unusual candidate configuration of EPIC~212700926 motivates a specific false-positive analysis. Because the two candidates have nearly identical periods, exhibit a small but significant period offset and transit at phases close to opposition (see Table \ref{tab:coorbital_summary}), we carry out a dedicated suite of false-positive scenarios spanning target-host eclipsing binaries (EBs), blended EBs, misaligned EBs, hybrid planet+binary configurations, hierarchical triple architectures, and split-host two-planet interpretations. We also consider apsidal EB configurations capable of producing timing drifts between eclipse sequences.

We define two cadence selections for these tests. First, we perform a fast event-window run, retaining only the cadences in fixed windows around the observed transits, in order to survey efficiently the relevant false-positive parameter space and identify the highest-ranking surviving alternatives. We then rerun the strongest physically viable scenarios on the full light-curve baseline, and those results are adopted as the conclusive values reported in Table~3. All scenarios are evaluated and compared against the MCMC co-orbital transit solution evaluated on the same cadence set through the BIC statistic (see Appendix \ref{app:architecture_eb_tests}). The eclipsing-binary component for each scenario is modelled using \texttt{PHOEBE}~\citep{Conroy2020}. For the mixed planet+binary and split-host configurations, the planetary component is modelled with \texttt{BATMAN} \citep{Kreidberg2015}. For each planetary candidate, the period and epoch are fixed to the observed ephemeris, the planet-to-star radius ratio is taken from the candidate depth or from the directly available $R_{\rm p}/R_{\star}$ estimate, the scaled semimajor axis is computed from the adopted host-star mass and radius, and the impact parameter is inferred from the observed transit duration unless a given scenario requires that quantity to be explicitly redefined. Accordingly, in the target-host hybrid models the planetary signal remains tied to the adopted properties of each EPIC~212700926 planet candidate, whereas in the split-host test the companion-hosted planet is recomputed self-consistently for each trial companion star. For the pure-EB families, the sidereal period and conjunction epoch are allowed to vary locally around the candidate ephemerides, the mean period, and the corresponding doubled-period aliases, so that the binary is not artificially forced to a rigid timing prescription.

A scenario is regarded as viable only if it returns a fit and simultaneously satisfies the corresponding physical and observational consistency tests: detached geometry, no stellar overlap at periastron, no Roche-lobe overflow, no implausible mass ratio, no unsupported depth of the secondary eclipse, and, for pure-EB families, a single-binary alternative capable of accounting for both observed transiting features rather than only one of them. Blended and split-host solutions are additionally required to remain compatible with the allowed dilution, the Robo-AO-2 contrast curve constraints, and the target LAMOST spectra limits (see Sections \ref{subsec:stellar} and \ref{subsec:AO}). Hierarchical configurations are additionally required to satisfy dynamical stability. For the apsidal variants, the fitted precession rate is accepted only if the unexplained difference between the fitted rate and the sum of the modelled general-relativistic, tidal, rotational, and, where applicable, explicit third-body contributions remains within the adopted tolerance.

\section{Methods: Co-orbital analysis}
\label{sec:coorbital_analysis}

The two transit-like candidates in EPIC~212700926 have nearly identical periods and a phase separation close to opposition. Such a configuration cannot be interpreted as an ordinary pair of adjacent non-resonant planets without additional dynamical checks. We therefore perform a dedicated 1:1-resonance analysis to evaluate whether the pair is compatible with a near-opposition, horseshoe-like co-orbital configuration. These tests are intended to assess dynamical plausibility, stability context, detectability biases, and follow-up prospects.

\subsection{Co-orbital geometry analysis}
\label{subsec:co_method_geometry}

We first quantify the observed co-orbital geometry using the mean period, the relative period separation, and the phase separation between the two periodic transiting candidates. The phase separation is computed from the two linear transit ephemerides as
\begin{equation}
    \Delta\phi =
    \left[
    \frac{T_{0,2}-T_{0,1}}{P_{\rm mean}}
    \right] \bmod 1,
    \qquad
    P_{\rm mean}=\frac{P_1+P_2}{2}.
\end{equation}
We then use the minimum wrapped phase separation,
\begin{equation}
    \Delta\phi_{\rm min}=\min(\Delta\phi,1-\Delta\phi),
\end{equation}
and convert it to an angular separation,
\begin{equation}
    \Delta\lambda_{\rm obs}=360^\circ\Delta\phi_{\rm min}.
\end{equation}
This ephemeris-based angle describes the observed timing geometry of the two transiting signals. It is used to distinguish between classical tadpole-like configurations, expected near the L4/L5 points, and near-opposition horseshoe-like configurations. However, it is not by itself a dynamical proof of co-orbital motion.

\subsection{Mass-radius estimation}
\label{subsec:co_method_mass_estimates}

Several of the dynamical tests used in the co-orbital analysis require an assumed planetary mass. Since no RV masses are available for the candidates, we estimate their masses from their radii using \texttt{SPRIGHT}\footnote{\url{https://github.com/hpparvi/spright}} \citep{Parviainen2024}. \texttt{SPRIGHT} is a Python-based probabilistic mass-density-radius relation for small exoplanets. Rather than fitting a single deterministic mass-radius power law, it models the joint distribution of planetary radius and bulk density as the posterior predictive distribution of an analytical mixture model. The model represents the radius-dependent density distribution as a combination of generalized Student's-$t$ components, with weights and locations informed by empirical small-planet samples and theoretical composition tracks.

The code provides pre-trained relations for different host-star samples, including relations calibrated for planets orbiting M dwarfs and FGK stars. Given the stellar parameters of EPIC~212700926 we adopt the FGK-star relation, and use the MCMC-derived planetary radii as input.

\subsection{Ordinary adjacent-planet and co-orbital mass-sum checks}
\label{subsec:co_method_hill_gascheau}

We first test the null dynamical interpretation in which the two signals are treated as an ordinary adjacent pair of non-resonant planets. Given their nearly identical periods, this hypothesis predicts a very small orbital separation. We therefore quantify the separation in units of the mutual Hill radius (see Equations \ref{eq:mutual_hill} and \ref{eq:hill_stability}). For two low-eccentricity, non-resonant planets, the usual Hill-stability scale is \(\Delta>2\sqrt{3}\)~\citep{Gladman1993}. If the separation falls below this threshold, the system is unstable, leading to close encounters, collisions, or ejections.

As a complementary co-orbital check, we evaluate the classical Gascheau mass-sum criterion for the triangular Lagrange solution \citep{Gascheau1843,Murray1999} (see Equation \ref{eq:gascheau_simple}). This condition is formally applicable to the circular equilateral L4/L5 configuration and does not by itself establish the stability of a finite-amplitude horseshoe orbit. We use it only as a first-order dynamical check that the total co-orbital mass is well below the classical triangular stability limit.

We also perform a near-opposition co-orbital consistency test to determine whether the inferred architecture remains dynamically coherent when the two signals are placed on the near-opposition branch of the 1:1 resonance. The purpose of this calculation is to test whether small, physically motivated perturbations around the inferred system remain compatible with horseshoe-like co-orbital motion. Each realization is initialized using a mean co-orbital semimajor axis computed from the observed mean period. The observed long-to-short period ratio, $\Pi$, is then converted into the corresponding Keplerian semimajor-axis ratio and used to assign slightly different initial semimajor axes to the two bodies. The resonant-angle separation is drawn around the measured near-opposition value. Periods, epochs, inclinations, stellar radius, and planetary radii are sampled from the MCMC posteriors, while planetary masses are recomputed from the sampled radii using \texttt{SPRIGHT}. The eccentricities are drawn independently from a Rayleigh distribution with scale parameter $\sigma_e=0.05$, rejecting and redrawing values with $e>0.15$. The arguments of periastron are drawn independently from uniform distributions over $[0,2\pi)$. The line-of-sight inclinations are sampled from their respective MCMC posteriors. Taking $\Omega_b=0$ as the reference direction, the relative longitude of ascending node is drawn from $\Delta\Omega\sim\mathcal{N}(0,(2^\circ)^2)$. The corresponding three-dimensional mutual inclination is then calculated from the sampled values of $i_b$, $i_c$, and $\Delta\Omega$. Each of the realizations is integrated for $10^4$ mean orbits using \texttt{REBOUND}\footnote{\url{https://rebound.hanno-rein.de/}} \citep{Rein2012,Rein2015}. We classify the outcomes from the resonant-angle behaviour, semimajor-axis exchanges, and the minimum planet-planet separation in mutual-Hill units, flagging systems that fall below $6\,R_{\rm H,m}$ as close-encounter or unstable.

\subsection{1:1-resonance stability maps}
\label{subsec:co_method_stability_map}

Section \ref{subsec:co_method_hill_gascheau} focuses on the dynamical viability of the observed EPIC~212700926 architecture itself, testing whether the measured system parameters are consistent with a stable near-opposition co-orbital configuration. Here we complement this analysis by exploring the surrounding 1:1 resonant phase space to determine whether the observed solution resides within a broader region that supports bounded co-orbital motion.

We map the local phase space of the 1:1 mean-motion resonance to determine whether the observed close-period pair occupies a region compatible with bounded co-orbital motion. Following the standard formulation of the 1:1 mean-motion resonance \citep{Leleu2015,Robutel2024}, we describe the co-orbital dynamics using the critical resonant angle
\begin{equation}
    \zeta =
    \lambda_1-\lambda_2 ,
    \label{eq:zeta_resonant_angle}
\end{equation}
where \(\lambda_i=M_i+\varpi_i\) is the mean longitude of body \(i\). Because the transit epochs of EPIC~212700926.01 and EPIC~212700926.02 imply a relative phase separation close to half an orbital cycle, the nominal stability map is initialized at the measured ephemeris-based angular separation, \(\zeta_0\simeq175.41^\circ\), rather than near the triangular L4/L5 equilibria. This choice reflects the measured timing geometry of the candidate pair and specifically tests whether the observed near-opposition configuration can correspond to a dynamically admissible horseshoe-like 1:1 resonance.

Similar to \citet{Leleu2019a}, we explore a grid in total co-orbital mass ratio, $\mu$, and period ratio, $\Pi$. The corresponding semimajor-axis ratio is initialized using Kepler's third law. The planetary masses for each candidate are the \texttt{SPRIGHT}-derived ones. For the nominal map we adopt circular, coplanar orbits and choose the initial longitudes such that
\begin{equation}
    \zeta(t_0)=\zeta_0 .
    \label{eq:initial_zeta}
\end{equation}
In this circular limit, the relative angular coordinate is equivalent to the co-orbital resonant angle.

For each point in the \((\Pi,\mu)\) grid, we integrate the planar three-body system for a fixed number of orbital periods and monitor the evolution of \(\zeta(t)\), the semimajor axes, and the planet-planet separation. Trajectories are classified as tadpole-like, horseshoe-like, large-libration or boundary-like, circulating, or unstable or close-encounter according to the behaviour of \(\zeta(t)\) and the occurrence of close approaches. A tadpole-like trajectory remains confined around one of the triangular L4/L5 regions, while a horseshoe-like trajectory shows large-amplitude libration spanning both triangular regions and avoiding close conjunction near \(\zeta=0^\circ\). The circulating cases, where the relative mean longitude is not confined to a bounded tadpole- or horseshoe-like domain, are not classified as co-orbital librators in our stability map.

The resulting maps test whether the observed period ratio, adopted total co-orbital mass ratio, and near-opposition phase fall within a region that supports bounded 1:1 libration. We also perform sensitivity tests, in which the initial resonant angle \(\zeta_0\), eccentricity, and mass fraction \(f_m\) are varied, to evaluate the robustness of the co-orbital interpretation to plausible changes in the initial conditions.

\subsection{Transit-timing forecasts, detectability bias, and horseshoe tests}
\label{subsec:co_method_ttv_horseshoe_tests}

We use \texttt{TTVFast}\footnote{\url{https://github.com/simonrw/ttvfast-python}} \citep{Deck2014} to generate representative transit-time sequences for the adopted co-orbital configuration. These integrations are used as timing forecasts and follow-up tests since the \ktwo baseline is much shorter than the expected co-orbital modulation timescale.

For the observed \ktwo transits, we compute O-C residuals by measuring the mid-transit time of each individual event using the posterior-median, candidate-specific transit models from the joint MCMC analysis. For each event, the transit centre is fitted together with a local linear baseline and timing uncertainties are estimated from 1000 bootstrap realizations, using blocks of three cadences to retain short-timescale correlations, and we adopt the 16th and 84th percentiles as the asymmetric uncertainty limits. For each candidate, we assign integer transit epochs, $E$, and fit a separate linear ephemeris, $T(E) = T_{0,\mathrm{lin}} + E P_{\mathrm{lin}}$. The observed O-C residuals are then calculated as $(O-C)_E = T_E-\left(T_{0,\mathrm{lin}}+E P_{\mathrm{lin}}\right)$. These observed O-C values are the only quantities used to assess whether measurable TTVs are present in the discovery data. For the \texttt{TTVFast} simulation, we compute the simulated transit times over a 6000-day baseline. To compare the observed and simulated timing scatter consistently, we select from the full 6000-day \texttt{TTVFast} integration the same epochs sampled by \ktwo for each candidate. We then fit a separate linear ephemeris to each simulated transit sequence and calculate its local O-C residuals in the same way as for the observations. This procedure removes the constant timing offset and the approximately linear timing drift across the short discovery window, leaving the nonlinear timing curvature that is measurable relative to a constant-period ephemeris over the \ktwo baseline.

We also construct a river diagram from the \texttt{TTVFast} simulated transit times by folding them on the mean co-orbital period, $P_{\rm mean}$. This representation follows the logic of TTV-aware transit-recovery approaches such as the RIVERS framework, based on the recognition of transit tracks in phase-epoch space in a river diagram \citep{Carter2012}, and used to visualize and recover signals whose timings depart from a strictly periodic ephemeris \citep{Leleu2021b,Leleu2022}. For each simulated transit, we compute the phase relative to $P_{\rm mean}$ and plot this folded phase as a function of the corresponding transit epoch. A strictly periodic signal would remain at an approximately fixed folded phase, whereas a dynamically perturbed co-orbital configuration can trace a curved or drifting track.

In addition, given that large TTVs can reduce the sensitivity of strictly periodic transit-search algorithms such as BLS or TLS, we define a simple fixed-period coherence proxy,
\begin{equation}
    \eta_{\rm coh}
    =
    \frac{1}{1+\sigma_{\rm TTV}/D},
\end{equation}
where \(\sigma_{\rm TTV}\) is the RMS timing scatter over a given observing window and \(D\) is the transit duration. This quantity is an estimate of how strongly simulated TTVs would smear a fixed-period transit fold. We compute it separately over the \ktwo observing window and over the full dynamical forecast baseline to illustrate why a co-orbital configuration may appear nearly periodic over a short discovery baseline while becoming strongly non-periodic over longer timescales.

As an additional horseshoe-specific check, we perform a normalized N-body test following the expected behaviour of horseshoe co-orbitals \citep{Cuk2012,Raymond2023a}. In a horseshoe configuration, the two bodies periodically exchange orbital energy and alternate their inner and outer orbital ordering. We therefore track sign changes in \(a_1(t)-a_2(t)\) as a proxy for semimajor-axis swaps, and measure the minimum planet-planet separation in units of the mutual Hill radius. Close approaches within a few mutual Hill radii indicate potentially unstable configurations, whereas separations above \(\sim6\,R_{\rm H,m}\) provide a conservative clearance scale for representative two-body horseshoe motion.

Finally, we assign a qualitative tidal-survival context based on the mean orbital period of the candidate pair. Tidal dissipation can affect close-in co-orbital configurations, particularly at short orbital periods where tides raised by the host star may alter the libration amplitude, eccentricity, or long-term survival of the resonance \citep{Leleu2015,Robutel2024}.

\subsection{Synthetic RV and \texorpdfstring{\(\alpha\)}{alpha} forecasts}
\label{subsec:co_method_rv_alpha}

No high-resolution RV time series is currently available for EPIC~212700926. We therefore compute synthetic forecasts using the adopted stellar mass, the candidate orbital periods and inclinations, and the planetary masses inferred from the mass-radius relation (see Section \ref{subsec:co_method_mass_estimates}). For each candidate, we estimate the circular RV semi-amplitude \(K_i\). We then compute the approximate net circular signal expected from two co-orbital components separated by the resonant angle \(\zeta\),
\begin{equation}
    K_{\rm net}
    \simeq
    \sqrt{
    K_1^2 + K_2^2 + 2K_1K_2\cos\zeta
    }.
\end{equation}
This quantity illustrates the degree of cancellation expected when two comparable-mass co-orbitals are observed close to opposition \citep{Laughlin2002,Leleu2015,Leleu2017,LilloBox2018a,Robutel2024}.

We also compute the expected value of the co-orbital \(\alpha\) test, which measures the offset between the transit ephemeris and the RV phase expected for a single planet on the same orbit \citep{Leleu2017,LilloBox2018a,LilloBox2018b,Balsalobre-Ruza2024}. In the low-eccentricity limit, the co-orbital contribution scales approximately as
\begin{equation}
    \alpha \simeq \frac{m_t}{m_p}\sin\zeta ,
\end{equation}
where \(m_t/m_p\) is the co-orbital-to-primary mass ratio. For a near-opposition configuration, \(\sin\zeta\) is small, so a weak or null \(\alpha\) signal is expected even for comparable-mass co-orbitals. In an observational application, the interpretation of \(\alpha\) would also require constraints on eccentricity, since the phase offset is degenerate with terms proportional to \(e\cos\omega\). These synthetic calculations are therefore used only to guide RV follow-up and to interpret the expected detectability of the proposed near-opposition configuration.

\section{Results}
\label{sec:results}

\subsection{The EPIC~212700926 system}
\label{subsec:epic212700926}

EPIC~212700926 (Gaia~DR3 3625180894380036480) is a faint ($K_p=15.215$ mag, $G=15.1781$ mag, $T=14.5595$ mag) star observed during Campaign~17 of the \ktwo mission on channel~23. Its coordinates are $(\alpha,~\delta)$(J2000) = (13:17:43.85,-08:14:11.77) and it is located at a distance of $605.6\,{\rm pc}$ \citep{Bailer-Jones2021}. The adopted stellar properties are \teff$=4765.77\,\mathrm{K}$, \logg$=4.6023$, $M_\star=0.761978\,M_\odot$, \feh$=0.0923$ \citep{Khalatyan2024} and $R_\star=0.8336\,R_\odot$ and $L_\star=0.29495\,L_\odot$ \citep{GaiaCollaboration2023}. The corresponding \emph{Kepler}-band quadratic limb-darkening coefficients interpolated from \citet{Claret2018} are $u_1=0.5983$ and $u_2=0.1273$. The catalog-based stellar properties are consistent with the spectroscopic information from the LAMOST DR11 spectrum \citep{Cui2012} that classifies EPIC~212700926 as a K3-dwarf star.

\subsection{Transit and vetting results}
\label{subsec:results_transit_vetting}

Using the method explained in Section \ref{sec:tfaw}, we identified two significant transit-like signals around EPIC~212700926, hereafter EPIC~212700926.01 and EPIC~212700926.02. The two signals were recovered with \tls periods, transit times and significances of 9.4885 days, $T_{0}=3351.5842~(BJD-2454833)$ with ${\rm SDE}=19.21$ and 9.4821 days, $T_{0}=3346.6984~(BJD-2454833)$ with ${\rm SDE}=19.66$ respectively. \texttt{CETRA} finds compatible results of 9.4874 days with $T_{0}=3351.5811~(BJD-2454833)$ and 9.4832 days with $T_{0}=3346.7031~(BJD-2454833)$ for the \tfaw lightcurve and similar results for the original \eve data.

\begin{figure*}
    \includegraphics[width=0.9\textwidth]{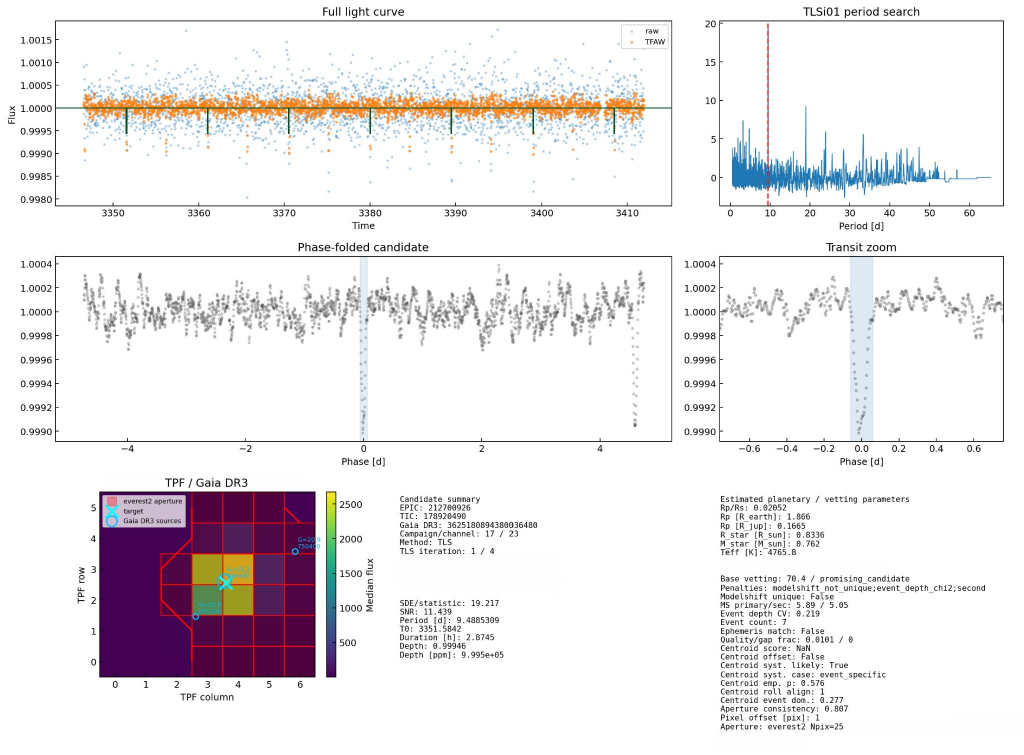}
    \caption{\texttt{TFAW} pipeline summary file for EPIC~212700926.01. The upper-left panel shows the original \eve photometry and \tfaw-corrected light curve; the vertical markers identify the predicted transit epochs. The upper-right panel shows the \tls periodogram, with the red dashed line marking the detected period. The middle panels show the phase-folded candidate and a zoom around transit; the blue shaded region indicates the adopted transit window. The lower-left panel shows the \ktwo Target Pixel File (TPF). The red outline marks the \eve aperture, the cross marks the position of the target and the open circles mark the \gaia DR3 nearby sources. It also includes a brief summary of the vetting tests results (N.B. these vetting results from the general \tfaw analysis are the ones used in our standard transiting candidate search).}
    \label{fig:tfaw_detection_summary1}
\end{figure*}

\begin{figure*}
    \includegraphics[width=0.9\textwidth]{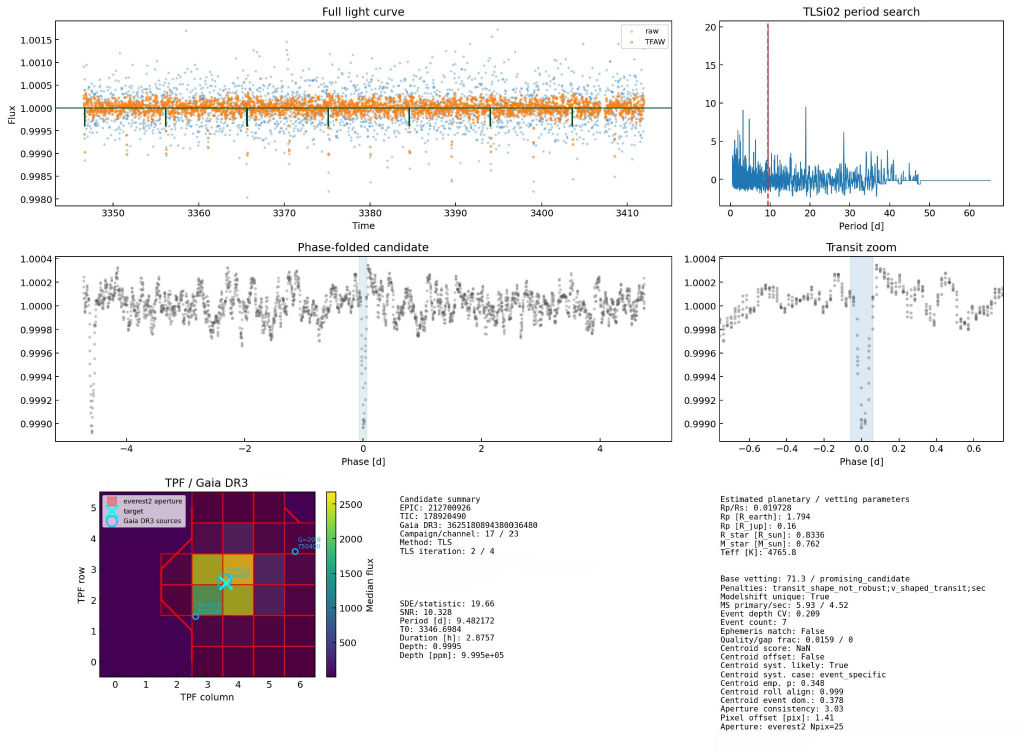}
    \caption{Same as Fig.~\ref{fig:tfaw_detection_summary1} but for EPIC~212700926.02.}
    \label{fig:tfaw_detection_summary2}
\end{figure*}

As explained in Section \ref{subsec:methods_vetting_combined_lc}, we constructed a combined multi-candidate \tfaw light curve. 39 cadences associated with EPIC~212700926.01 and 40 cadences associated with EPIC~212700926.02 were replaced by the corresponding candidate-specific reconstructions. This combined light curve was then used for the empirical depth measurements, null-depth tests, external vetters, false-positive calculations, architecture-specific eclipsing-binary tests, and the joint MCMC transit fit.

\begin{figure*}
    \centering
    \includegraphics[width=0.95\textwidth]{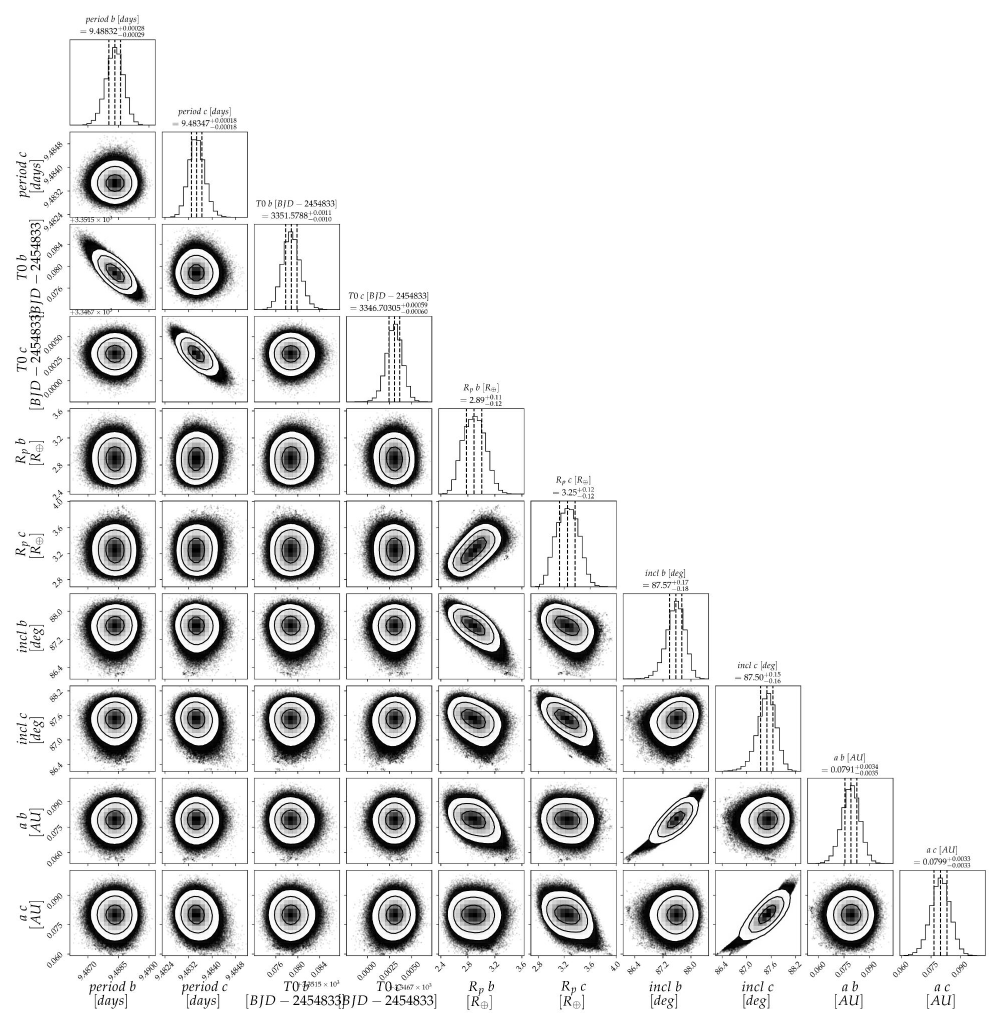}
    \caption{Posterior corner plot for the simultaneous two-candidate transit fit of EPIC~212700926.}
    \label{fig:mcmc_corner}
\end{figure*}

\begin{figure*}
    \begin{tabular}{cc}
       \includegraphics[width=0.4\textwidth]{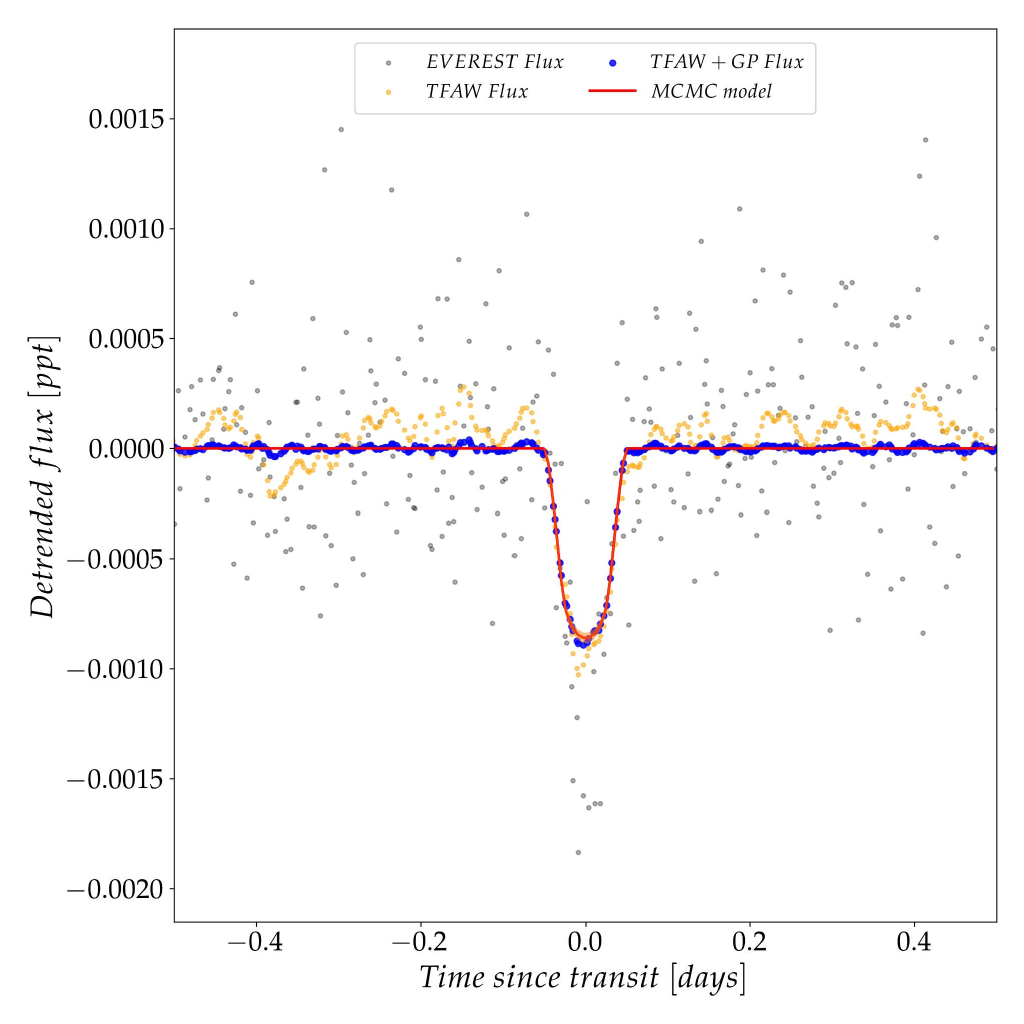}  & \includegraphics[width=0.4\textwidth]{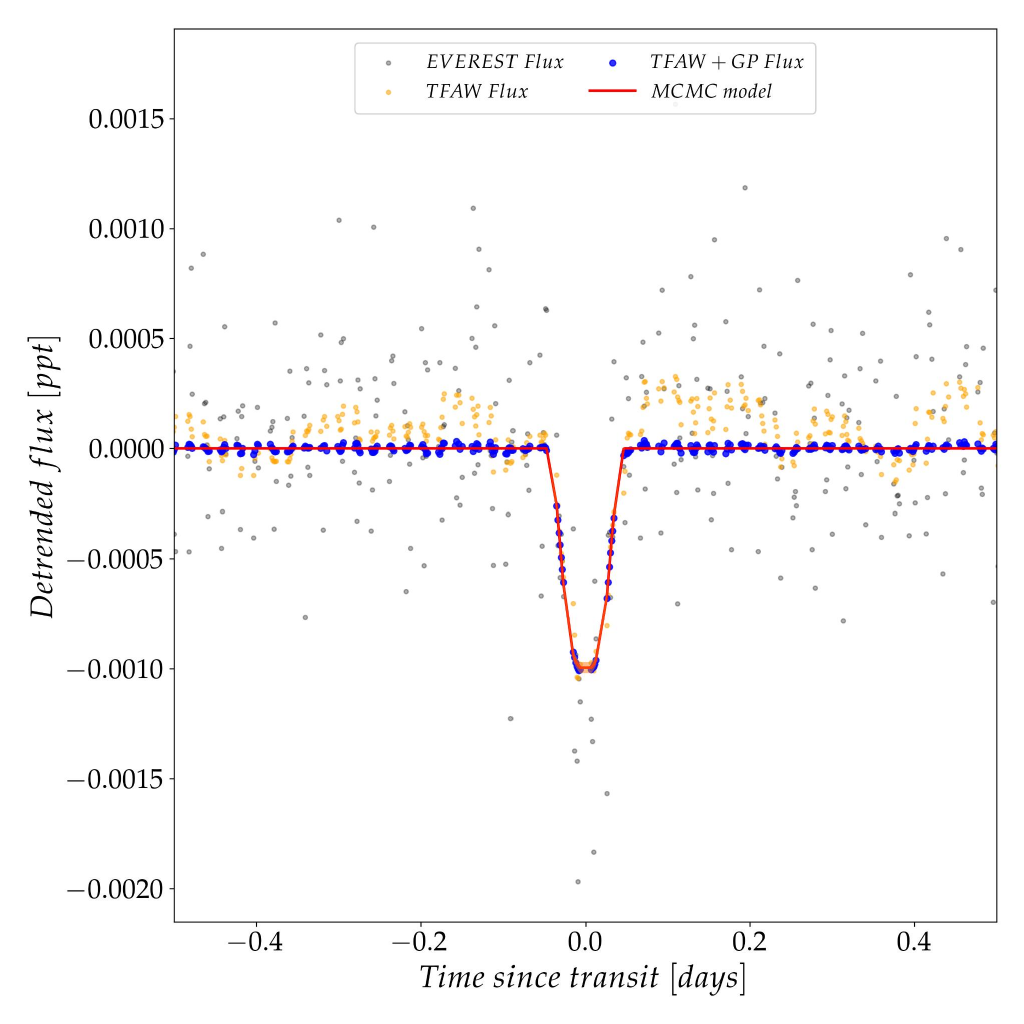} \\
    \end{tabular}
    \caption{\eve (gray points), \tfaw-corrected (orange points), and \tfaw+ GP corrected (blue points) light curves and superposed MCMC best-fit transit model (red line) for EPIC~212700926.01 (left) and EPIC~212700926.02 (right).}
    \label{fig:mcmc_phasefolds}
\end{figure*}

The simultaneous MCMC transit model provides well-constrained ephemerides and transit geometries for both signals. The fitted periods are $P_{\rm b}=9.4883\pm0.0003$~d and $P_{\rm c}=9.4835\pm0.0002$~d and the corresponding transit epochs are $T_{0,{\rm b}}=3351.5788^{+0.0011}_{-0.0010}$ and $T_{0,{\rm c}}=3346.7031\pm0.0006$. The fitted radii are $R_{\rm p,b}=2.8933^{+0.1147}_{-0.1167}\,R_\oplus$ and $R_{\rm p,c}=3.2528^{+0.1194}_{-0.1230}\,R_\oplus$. The candidates orbit their host star at distances of $a_{\rm b}=0.0791^{+0.0034}_{-0.0035}~\rm AU$ and $a_{\rm c}=0.0799\pm0.0033~\rm AU$ with orbital inclinations of $i_{\rm b}={87.5714^{+0.1659}_{-0.1800}}\,\rm deg$ and $i_{\rm c}={87.4985^{+0.1451}_{-0.1570}}\,\rm deg$. The fitted stellar radius is $R_{\star}=0.8370^{+0.0465}_{-0.0444}R_{\odot}$ which is compatible with the catalogued value. Their \texttt{SPRIGHT}-derived masses are $M_{\rm b}=10.13\,M_\oplus$ and $M_{\rm c}=11.69\,M_\oplus$, which implies bulk densities of $\rho_{\rm p,b}=2.31^{+0.30}_{-0.25}~{\rm g\,cm^{-3}}$ and $\rho_{\rm p,c}=1.87^{+0.23}_{-0.19}~{\rm g\,cm^{-3}}$ and escape velocities of $v_{\rm esc}\simeq20.9~{\rm km\,s^{-1}}$ and $21.2~{\rm km\,s^{-1}}$. Their corresponding incident fluxes are $47.14$ and $46.20\,S_\oplus$, and assuming a bolometric albedo of $A_{\rm B}=0.3$ (similar to that of the Earth and Neptune), the equilibrium temperatures are $T_{\rm eq}\simeq668$ and $664\,{\rm K}$, respectively. The main transit parameters are summarized in Table~\ref{tab:epic212700926_all}, and the posterior corner plot and phase-folded model overlays are shown in Figs.~\ref{fig:mcmc_corner} and \ref{fig:mcmc_phasefolds}.

\begin{table}
    \centering
    \caption{Summary of stellar and planetary parameters obtained for EPIC~212700926. Panel A lists the host-star properties including \gaia, SHBoost data and catalogued magnitudes. Panel B summarizes the main planetary and orbital parameters of both candidates.
}
    \label{tab:epic212700926_all}
    
\scriptsize

\begin{tabular}{lrr}
\hline
\multicolumn{3}{c}{\textbf{A. Host-star properties}} \\
\hline
& \multicolumn{2}{c}{Value} \\
\hline
EPIC ID & \multicolumn{2}{c}{212700926} \\
TIC ID & \multicolumn{2}{c}{178920490} \\
Gaia DR3 source ID & \multicolumn{2}{c}{3625180894380036480} \\
RA (J2000) & \multicolumn{2}{c}{13:17:43.85} \\
Dec (J2000) & \multicolumn{2}{c}{-08:14:11.77} \\
Distance [pc] & \multicolumn{2}{c}{$605.58^{+12.50}_{-16.78}$} \\
\hline
\teff [K] & \multicolumn{2}{c}{$4765.8\pm69.1$} \\
\logg & \multicolumn{2}{c}{$4.6023\pm0.0276$} \\
\feh & \multicolumn{2}{c}{$0.0923\pm0.1063$} \\
$M_\star$ [$M_\odot$] & \multicolumn{2}{c}{$0.7620\pm0.035$} \\
$R_\star$ [$R_\odot$] & \multicolumn{2}{c}{$0.8336^{+0.0718}_{-0.0310}$} \\ 
$L_\star$ [$L_\odot$] & \multicolumn{2}{c}{$0.2950^{+0.0738}_{-0.0369}$} \\
\hline
$K_{\rm p}$ [mag] & \multicolumn{2}{c}{$15.215$} \\
$G$ [mag] & \multicolumn{2}{c}{$15.1781$} \\
$T$ [mag] & \multicolumn{2}{c}{$14.5595$} \\
\hline
\verb|GOF_AL| & \multicolumn{2}{c}{$3.07$} \\
\verb|D| & \multicolumn{2}{c}{$2.21$} \\
$RUWE$ & \multicolumn{2}{c}{$1.16$} \\
\hline
\multicolumn{3}{c}{\textbf{B. Candidate parameters}} \\
\hline
 & EPIC~212700926.01 & EPIC~212700926.02 \\
\hline
$P$ [d] &
$9.4883\pm0.0003$ &
$9.4835\pm0.0002$ \\
$T_0$ [BJD$-2454833$] &
$3351.5788^{+0.0011}_{-0.0010}$ &
$3346.7031\pm0.0006$ \\
Duration [h] &
$2.0307^{+0.0502}_{-0.0465}$ & $1.8334^{+0.0452}_{-0.0389}$ \\
\tfaw depth [ppm] &
$638.5\pm14.8$ &
$524.2\pm16.5$ \\
$R_{\rm p}$ [$R_\oplus$] &
$2.8933^{+0.1147}_{-0.1167}$ &
$3.2528^{+0.1194}_{-0.1230}$ \\
$i$ [deg] &
$87.5714^{+0.1659}_{-0.1800}$ &
$87.4985^{+0.1451}_{-0.1570}$ \\
$a$ [AU] &
$0.0791^{+0.0034}_{-0.0035}$ &
$0.0799\pm0.0033$ \\
Incident flux [$S_\oplus$] &
$47.14$ &
$46.20$ \\
$T_{\rm eq}$ [K] &
$668$ &
$664$ \\
$M_{\rm p}$ [$M_\oplus$] &
$10.13$ &
$11.69$ \\
$\rho_{\rm p}$ [g\,cm$^{-3}$] &
$2.31^{+0.30}_{-0.25}$ &
$1.87^{+0.23}_{-0.19}$ \\
$v_{\rm esc}$ [km\,s$^{-1}$] &
$20.9$ &
$21.2$ \\

\hline
\end{tabular}

\vspace{0.5em}
\begin{minipage}{0.95\textwidth}
\footnotesize

\end{minipage}
\end{table}

The ephemeris-specific null-depth tests (see Section \ref{subsec:methods_vetting_target}) confirm that the measured depths are associated with the candidate ephemerides rather than with generic residual structure in the detrended light curve. For EPIC~212700926.01, the true-ephemeris depth is $626.9\pm14.9$~ppm, while the null-depth distribution has a median of $-0.84$~ppm and a scatter of $90.7$~ppm, giving a robust significance of $6.92\sigma$. For EPIC~212700926.02, the true-ephemeris depth is $492.3\pm16.1$~ppm, while the null-depth distribution has a median of $-0.21$~ppm and a robust scatter of $84.6$~ppm, giving a robust significance of $5.82\sigma$. For both candidates this returns an empirical false-alarm probability of $<0.001$.

\begin{figure*}
    \centering
    \includegraphics[width=0.98\textwidth]{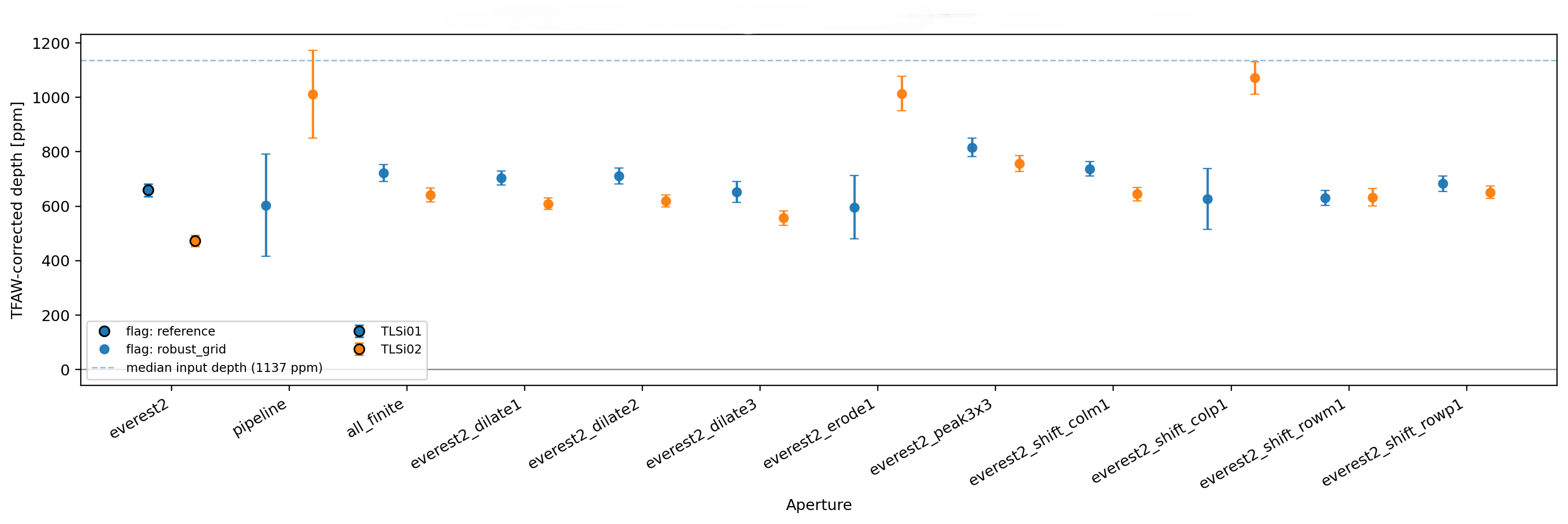}
    \caption{Aperture-depth grid for EPIC~212700926.01 (blue points) and EPIC~212700926.02 (orange points). The figure compares measured depths across the native \eve aperture, \ktwo pipeline aperture, broad test apertures, shifted apertures, and small/difference-image apertures.}
    \label{fig:aperture_depth_grid}
\end{figure*}

The aperture-depth analysis supports the persistence of both transit-like signals across reasonable aperture choices. In the native \eve aperture, the measured depths are $659.1\pm23.1$~ppm for EPIC~212700926.01 and $473.2\pm20.3$~ppm for EPIC~212700926.02, with SNR ratios of 28.6 and 23.3. EPIC~212700926.01 remains relatively stable across the robust aperture families. EPIC~212700926.02 is more aperture-sensitive. The largest deviations occur in small or strongly perturbed custom apertures. For example, the \ktwo pipeline aperture is relatively small for this target (3x2 pixels) and slightly off-centered thus explaining the larger uncertainties for both candidates. Overall, the aperture-depth grid does not reveal an aperture-dependent depth trend that could point towards an off-target contaminant. The aperture-depth summary is shown in Fig.~\ref{fig:aperture_depth_grid}.

From the adopted catalogued stellar parameters we obtain a stellar density of $1.315\,\rho_\odot$. Using the method explained in Section \ref{subsec:methods_vetting_target} the resulting stellar densities are $\rho_{\star,{\rm b}}=1.252^{+0.310}_{-0.265}\,\rho_\odot$ for EPIC~212700926.01 and $\rho_{\star,{\rm c}}=1.293^{+0.295}_{-0.255}\,\rho_\odot$ for EPIC~212700926.02 which are consistent with the adopted stellar parameters and with a common-host scenario.

\begin{figure}
    \centering
    \includegraphics[width=0.5\textwidth]{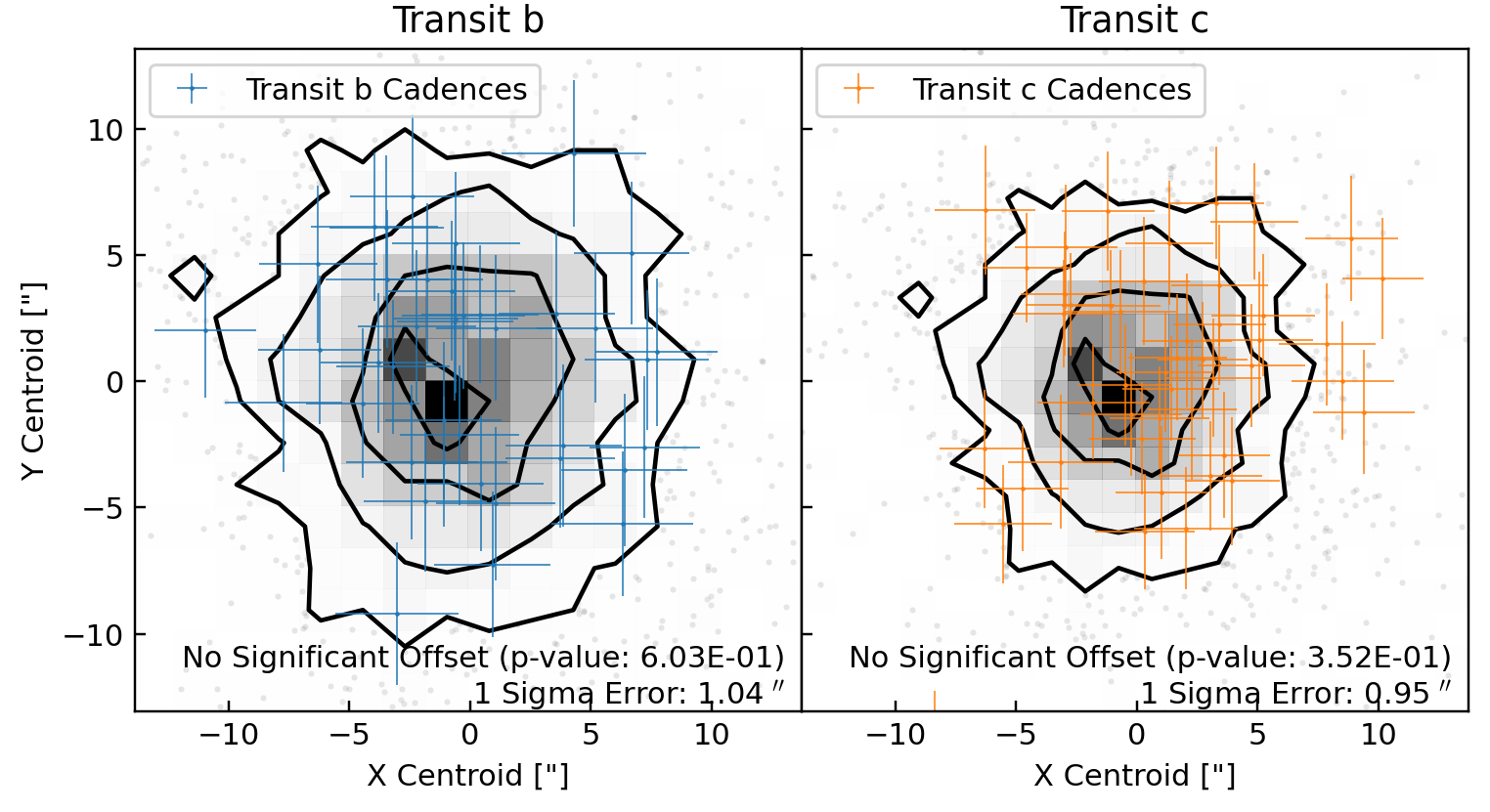}
    \caption{\texttt{vetting} centroid plots for EPIC~212700926.01 (left) and EPIC~212700926.02 (right). The in-transit cadences centroid locations are denoted in blue (EPIC~212700926.01) and orange (EPIC~212700926.02) while the out-of-transit centroid locations are denoted in grey. The 1$\sigma$, 2$\sigma$, and 3$\sigma$ contours of the centroids of the out-of-transit cadences are also represented.}
    \label{fig:centroid}
\end{figure}

The \texttt{vetting} centroid test finds no significant external centroid offset for either candidate (Fig.~\ref{fig:centroid}). The in-transit centroid distributions of EPIC~212700926.01 and EPIC~212700926.02 are consistent with the out-of-transit centroid cloud, with empirical $p$-values of $0.603$ and $0.352$, respectively. The corresponding centroid uncertainties are $1.04^{\prime\prime}$ for EPIC~212700926.01 and $0.95^{\prime\prime}$ for EPIC~212700926.02. Interpreting these values as one-sigma localization uncertainties, background eclipsing sources displaced by more than approximately $3.1^{\prime\prime}$ and $2.9^{\prime\prime}$, respectively, are disfavoured at the $\sim3\sigma$ level as the origin of the transit-like signals.

\begin{figure}
    \centering
    \includegraphics[width=0.5\textwidth]{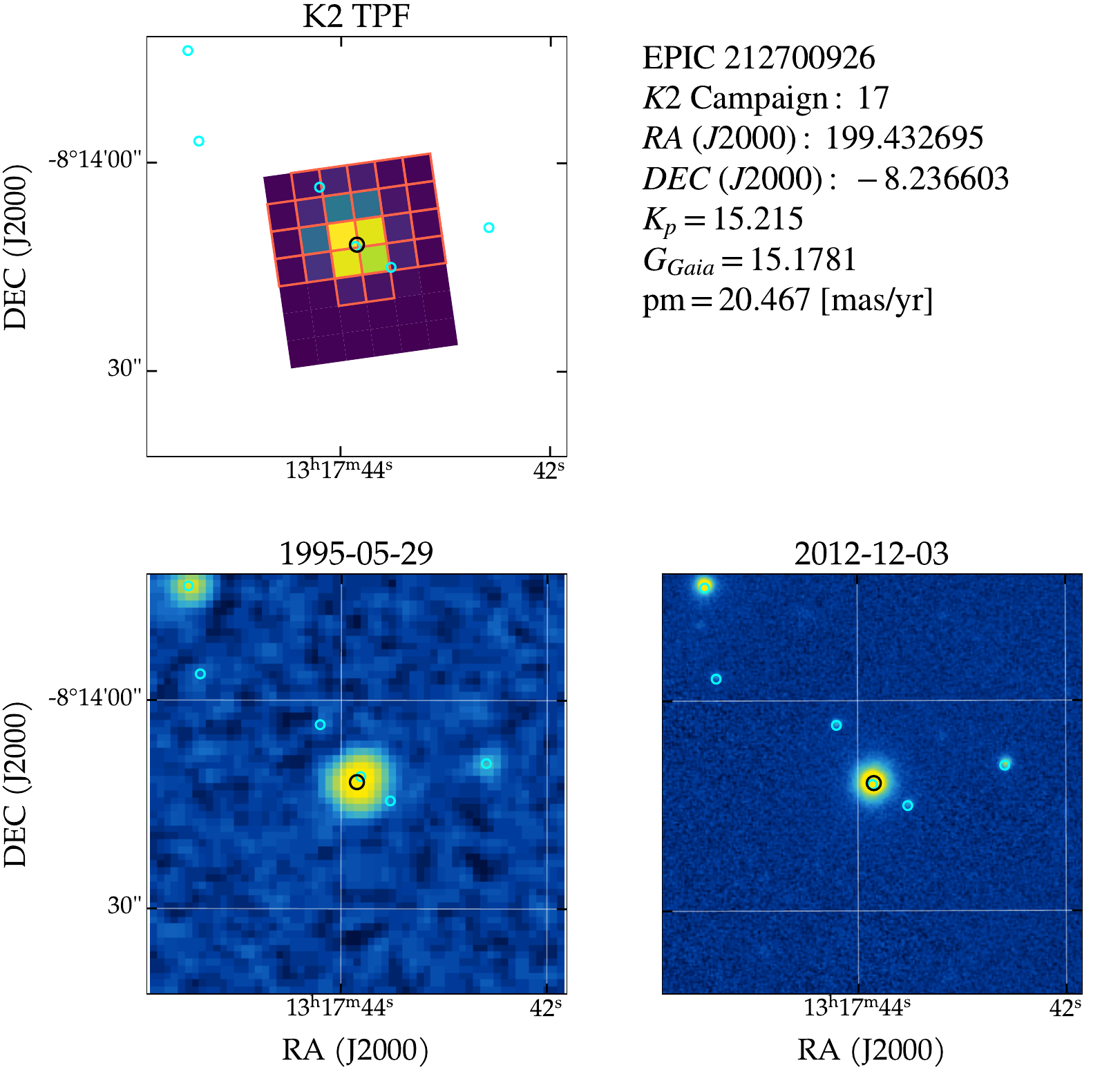}
    \caption{Seeing-limited imaging validation sheet for EPIC~212700926. Top left: \ktwo Target Pixel File (TPF) with the \eve aperture (red squares) superposed. Lower left: Palomar Observatory Sky Survey (POSS-I) image. Lower right: Pan-STARRS DR2 image. \gaia DR3 sources are represented with colored circles.}
    \label{fig:archival}
\end{figure}

The \gaia DR3 astrometric analysis and neighbour search identifies two sources within the \eve aperture (see Figs.~\ref{fig:tfaw_detection_summary1}, \ref{fig:tfaw_detection_summary2} and \ref{fig:archival} and Table \ref{tab:epic212700926_gaia_data}). The \gaia DR3 astrometric parameters for EPIC~212700926 are \verb|GOF_AL|$=3.07$, \verb|D|$=2.21$, and \verb|RUWE|$=1.16$. The two \gaia sources are substantially fainter, with $G=20.56$ mag for Gaia DR3~3625180894379555200 and $G=20.88$ mag for Gaia DR3~3625180894379750400, and under the \emph{Kepler}/\ktwo detection limit (which falls from $\sim50\%$ for stars with $K_{p}=16$ mag to less than $20\%$ for stars fainter than $K_{p}=18$ mag \citep{Wolniewicz2021}). The brighter contaminant has \verb|GOF_AL|$=0.95$, \verb|D|$=1.04$, and \verb|RUWE|$=1.06$. The fainter contaminant has \verb|GOF_AL|$=3.29$ and \verb|D|$=2.58$, while no \verb|RUWE| value is available. In both cases the astrometric-quality indicators are well below the thresholds defined in \ref{subsec:gaia}.

The combined flux contribution from both contaminating sources is small, with a total contaminant-to-target flux ratio of $0.01224$, corresponding to a primary-source dilution factor $\gamma_{\rm pri}=1.01224$. Thus, if the transits occur on the target, the intrinsic depths are increased by $\simeq 1.2\%$ relative to the observed MCMC-derived depths.

\begin{table*}
    \centering
    \caption{Comparison of the \gaia DR3 astrometric properties for EPIC~212700926 and contaminating background stars.}
    \label{tab:epic212700926_gaia_data}
    \begin{tabular}{llllll}
\hline
EPIC & \gaia DR3 & $G$ [mag] & \verb|GOF_AL| & \verb|D| & $RUWE$ \\
\hline
212700926 & 3625180894380036480 & 15.18 & 3.07 & 2.21 & 1.16 \\
\hline
-- & 3625180894379555200 & 20.56 & 0.95 & 1.04 & 1.06 \\
-- & 3625180894379750400 & 20.88 & 3.29 & 2.58 & -- \\
\hline
\end{tabular}
\end{table*}

\begin{figure}
    \centering
    \includegraphics[width=0.5\textwidth]{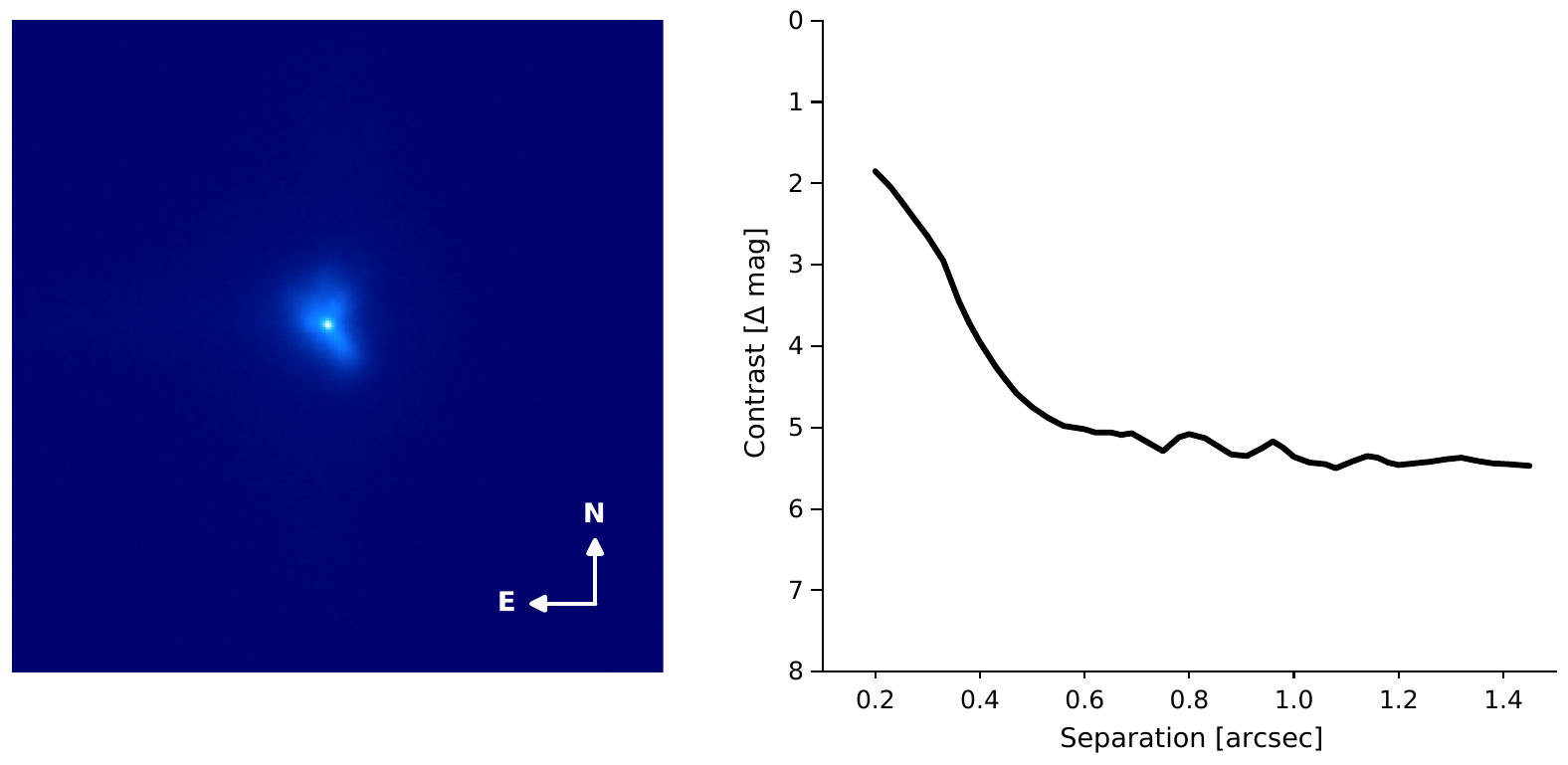}
    \caption{Left panel: Robo-AO-2 high-angular-resolution sub-frame for EPIC~212700926. North up, East left. Caption size is $330\times330$ pixels. Pixel size is $0.0175\arcsec$. Right panel: Visible Imaging Camera (VIC), Longpass 600 nm filter contrast curve.}
    \label{fig:contrast_curve}
\end{figure}

The independent vetters do not identify a strong odd/even, secondary-eclipse, transit-duration, flux-contamination, outlier-transit, or phase-coverage false-positive trigger for either signal. \texttt{EDI-Vetter Unplugged} returns a formal false-positive flag for both candidates, driven primarily by the uniqueness criterion, while the even/odd, secondary-eclipse, duration, phase-coverage, and flux-contamination flags remain false. For \texttt{Exovetter}, the odd/even depth comparison is not significant, with odd/even significance values of $0.49\sigma$ for EPIC~212700926.01 and $1.18\sigma$ for EPIC~212700926.02, and the transit phase coverage is complete for both signals. The \texttt{VizTransits} and \texttt{LeoTransitEvents} tests do not identify the detections as being dominated by isolated problematic events, and the independent \texttt{Exovetter} centroid cross-check does not provide evidence for a significant off-target source. The remaining tests do not identify a compelling secondary-eclipse, event-dominated, or transit-shape failure mode. The SWEET test reports periodicity warnings at the transit period and half-period; we retain these as harmonic-periodicity flags, but do not treat them as standalone rejection criteria given the unusual near-1:1 architecture of the two signals. The probabilistic false-positive assessment with \tri returns multiplicity-corrected FPPs of $0.04$ for EPIC~212700926.01 and $1.46\times10^{-4}$ for EPIC~212700926.02, using our contrast curve (see Fig.~\ref{fig:contrast_curve}) as an additional input. The corresponding multiplicity-corrected NFPP values are $0.0028$ and $1.04\times10^{-11}$. Thus, EPIC~212700926.02 is strongly favoured by \tri, while EPIC~212700926.01 remains above the statistical-validation thresholds. As mentioned in Section \ref{subsec:methods_vetters}, we do not interpret the multiplicity-corrected FPPs as supporting the co-orbital hypothesis, since co-orbital architectures were not present in the population used to derive the multiplicity boost.

Finally, as described in Section~\ref{subsec:methods_eb_tests}, we carried out the architecture-specific false-positive analysis for target-star EB, blended-EB, hybrid planet-plus-EB, and hierarchical-triple configurations. Throughout this analysis we adopted the SHBoost+\gaia\ stellar parameters $T_{\rm eff}=4765.77$ K, $R_\star=0.8336\,R_\odot$, $M_\star=0.761978\,M_\odot$, $\log g=4.6023$, and $[{\rm Fe/H}]=0.0923$.

\begin{figure*}
    \centering
    \includegraphics[width=0.8\textwidth]{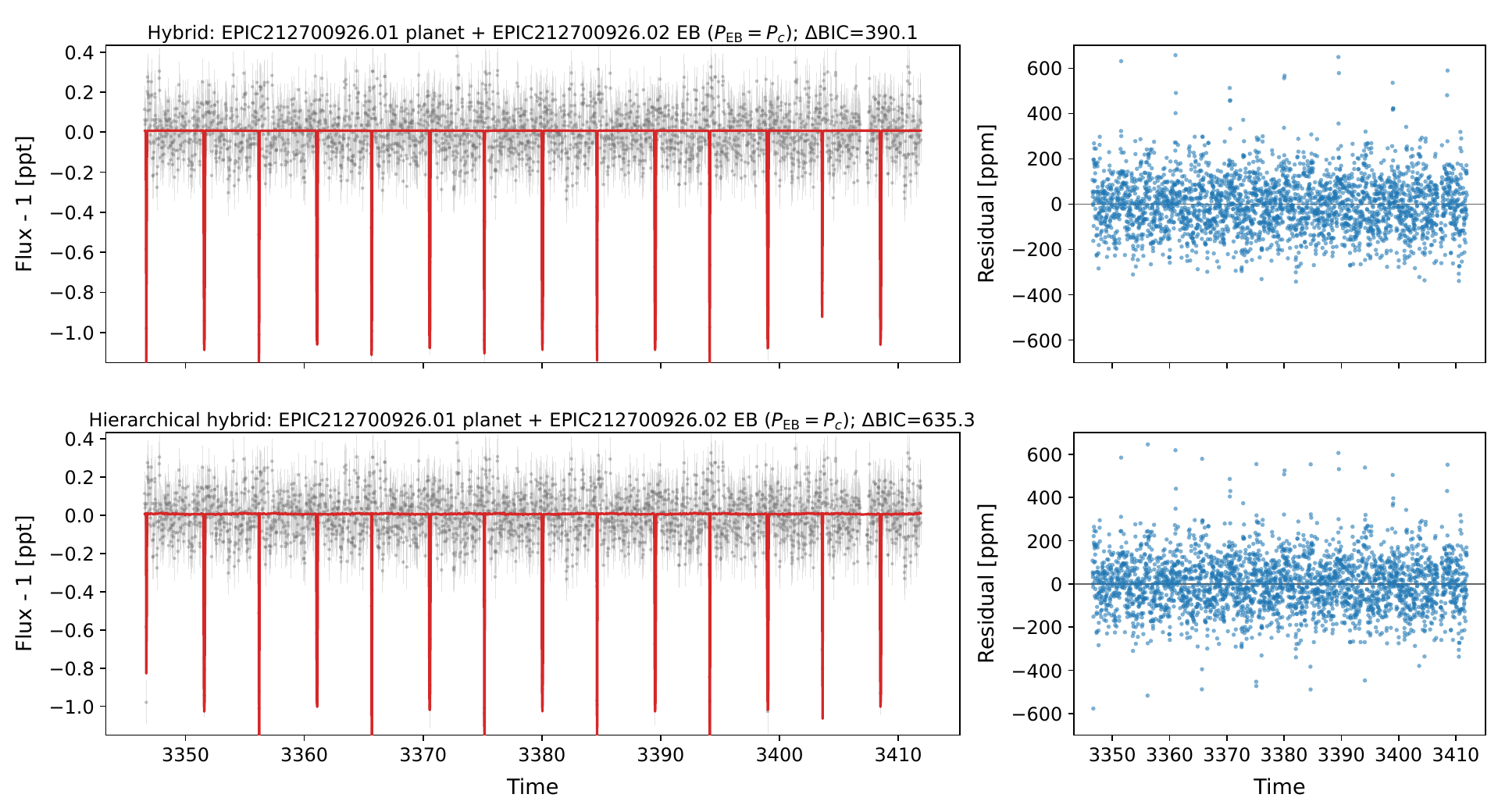}
    \caption{Left: Full-baseline fits for the \tfaw-corrected light curve. Right: residuals for the two best false-positive alternatives to EPIC~212700926.}
    \label{fig:phoebe_eb_surviving}
\end{figure*}

The resulting comparison is summarized in Table~\ref{tab:phoebe_eb}, and the two best full-baseline false-positive alternatives are shown in Fig.~\ref{fig:phoebe_eb_surviving}. The least-disfavoured surviving false positive is a hybrid planet-plus-blended-EB configuration in which EPIC~212700926.01 is represented by a transiting planet with $P=P_b$ and EPIC~212700926.02 is modelled as a diluted blended EB. However, it still remains worse than the co-orbital planetary transits reference by $\Delta \mathrm{BIC}_{\rm MCMC}=+390.1$. In its best-fit form, the EB consists of two cool dwarfs with $T_1\simeq3900$ K, $T_2\simeq3750$ K, $R_1\simeq0.52\,R_\odot$, $R_2\simeq0.47\,R_\odot$, $q\simeq0.91$, $a\simeq19.16\,R_\odot$, $e\simeq0.45$, and $i\simeq87.04^\circ$. The periastron separation is $r_{\rm peri}\simeq10.54\,R_\odot$, giving $(R_1+R_2)/r_{\rm peri}\simeq0.094$, and the maximum Roche-lobe filling factor is $\simeq0.127$. The configuration is intrinsically contrived: it requires a deep EB eclipse ($\sim1.58\times10^{5}$ ppm) to be diluted by a contaminant contributing only $7.51\times10^{-3}$ of the total flux ($\Delta{\rm mag}\simeq5.30$) in order to match the observed $\sim1.18\times10^{3}$ ppm event depth. The contaminating source must therefore remain both faint and effectively hidden: the \ktwo vetting shows no significant centroid offset, while \gaia DR3 shows no obvious astrometric evidence for a bright perturbing companion, and the Robo-AO-2 contrast curve excludes objects so bright above $\sim0.8^{\prime\prime}$. Thus, the remaining viable scenario is restricted to an undetected, weakly contributing contaminant.

The next least-disfavoured full-baseline alternative is the static hybrid planet-plus-hierarchical-EB model, with \(\Delta\mathrm{BIC}_{\rm MCMC}=+635.3\), although it requires the bound inner binary to contribute approximately \(6.1\%\) of the total light and therefore remains in tension with the apparently single-star LAMOST spectrum. Among the pure hierarchical-triple configurations, allowing apsidal motion improves the numerical fit from \(\Delta\mathrm{BIC}_{\rm MCMC}=+1675.3\) to \(+979.0\). However, the apsidal solution remains physically non-viable because it does not provide a self-consistent explanation of both complete event sequences and fails the adopted physical apsidal-motion criterion.

\begin{table*}
    \centering
    \scriptsize
    \caption{Representative best-fitting examples from each false-positive scenario family tested for EPIC~212700926. The column $k$ gives the number of model parameters included in the BIC computation (see Appendix \ref{app:architecture_eb_tests}).}
    \label{tab:phoebe_eb}
    \begin{tabular}{p{2.55cm}p{4.55cm}p{1.25cm}rrrp{3.9cm}}
\hline
Scenario family &
Representative configuration &
Baseline &
$k$ &
BIC &
$\Delta \mathrm{BIC}_{\rm MCMC}$ &
Notes \\
\hline

\multicolumn{7}{l}{\textit{Reference models}} \\

Two transiting planets &
EPIC~212700926 MCMC-derived two-candidate model &
Full &
15 &
$-43807.66$ &
0.00 &
Adopted reference for all full-baseline runs \\

Two transiting planets &
EPIC~212700926 MCMC-derived two-candidate model &
Windowed &
15 &
$-4682.81$ &
0.00 &
Adopted reference for all windowed runs \\

\hline
\multicolumn{7}{l}{\textit{Full-baseline runs}} \\

Hybrid planet + blended EB &
EPIC~212700926.01 planet + EPIC~212700926.02 blended EB,
$P_{\rm EB}=P_c$ &
Full &
7 &
$-43417.54$ &
$+390.12$ &
Strongest full-baseline false-positive model \\

Hybrid planet + hierarchical EB &
EPIC~212700926.01 planet + bound inner EB for
EPIC~212700926.02, $P_{\rm EB}=P_c$ &
Full &
12 &
$-43172.38$ &
$+635.28$ &
Worse fit; additional tension with the LAMOST spectrum \\

Hierarchical apsidal triple EB &
EPIC~212700926 single star + bound inner apsidal EB close to the
EPIC~212700926.02 ephemeris &
Full &
15 &
$-42828.70$ &
$+978.96$ &
Apsidal motion does not produce a physically viable fit to both event sequences \\

Hierarchical triple EB &
Same as above, without apsidal drift allowed &
Full &
14 &
$-42132.39$ &
$+1675.27$ &
Reproduces only one transit signal with strongly diluted secondary eclipses \\

\hline
\multicolumn{7}{l}{\textit{Windowed runs}} \\

Hybrid planet + apsidal blended EB &
EPIC~212700926.01 planet + EPIC~212700926.02 apsidal blended EB,
$P_{\rm EB}=P_c$ &
Windowed &
8 &
$-4444.08$ &
$+238.73$ &
Adding apsidal evolution does not improve the static hybrid model and requires an apsidal rate far above the calculated physical budget. \\

Blended EB &
Diluted EB with $P_{\rm EB}=2P_{\rm mean}$ and epoch tied to the
EPIC~212700926.02 train &
Windowed &
7 &
$-2545.48$ &
$+2137.33$ &
Fails to fit both transiting signals \\

Apsidal blended EB &
Diluted apsidal EB with $P_{\rm EB}=2P_{\rm mean}$ and epoch tied to
EPIC~212700926.02 &
Windowed &
8 &
$-2539.84$ &
$+2142.97$ &
No improvement over the static blended-EB family; apsidal precession rate criterion not satisfied \\

Hierarchical apsidal hybrid EB &
EPIC~212700926.01 planet + bound inner apsidal EB for
EPIC~212700926.02, $P_{\rm EB}=P_c$ &
Windowed &
13 &
$-3885.67$ &
$+797.14$ &
Worse than the non-apsidal hierarchical hybrid; apsidal precession rate criterion not satisfied \\

Hybrid planet + misaligned blended EB &
EPIC~212700926.01 planet + misaligned blended EB for
EPIC~212700926.02, $P_{\rm EB}=2P_c$ &
Windowed &
11 &
$-3859.47$ &
$+823.34$ &
Best accepted misaligned hybrid; predicts diluted secondary eclipses \\

Misaligned blended EB &
Misaligned diluted EB with $P_{\rm EB}=2P_b$ and epoch tied to the
EPIC~212700926.01 ephemeris &
Windowed &
11 &
$3699.47$ &
$+8382.28$ &
Best accepted pure-EB misaligned model; predicts strongly diluted primary/secondary eclipses \\

Split-host two-planet &
EPIC~212700926.01 on the target + EPIC~212700926.02 on an unresolved companion star &
Windowed &
4 &
$-4580.06$ &
$+102.75$ &
Requires a 28.1\% contaminating flux contribution; tension with the LAMOST spectrum \\

Target-star EB &
EPIC~212700926 as EB primary with $P_{\rm EB}=2P_{\rm mean}$ tied to
the EPIC~212700926.01 ephemeris &
Windowed &
8 &
$-2830.58$ &
$+1852.23$ &
Reproduces only one transit sequence and requires extreme transit depth suppression and a primary mass of $0.152\,M_\odot$ \\

Target-star apsidal EB &
EPIC~212700926 as EB primary with apsidal drift and
$P_{\rm EB}=P_{\rm mean}$ tied to the EPIC~212700926.02 ephemeris &
Windowed &
9 &
$-2630.97$ &
$+2051.84$ &
The explicit apsidal control remains strongly disfavoured \\

Misaligned target-star EB &
EPIC~212700926 as EB primary with tilted eclipse geometry and
$P_{\rm EB}=P_b$ tied to the EPIC~212700926.01 train &
Windowed &
10 &
$-3187.06$ &
$+1495.75$ &
The misaligned control remains strongly disfavoured, reproduces only one transit sequence, and predicts strongly diluted secondary eclipses \\

\hline
\end{tabular}

\end{table*}

\subsection{Co-orbital analysis results}
\label{subsec:results_coorbital}

\begin{figure}
    \centering
    \includegraphics[width=0.5\textwidth]{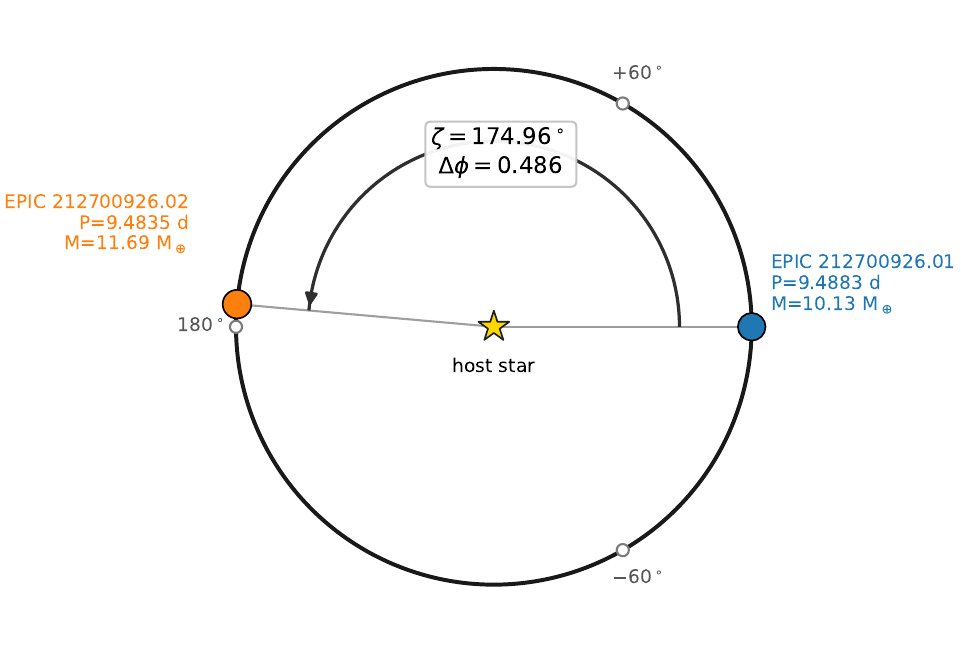}
    \caption{Observed co-orbital timing geometry of EPIC~212700926.01 and EPIC~212700926.02. The diagram shows the relative phase separation of the two transiting planet candidates, reference longitudes, and the near-opposition geometry expected for a horseshoe-like configuration.}
    \label{fig:coorbital_geometry}
\end{figure}

The final ephemerides imply a mean period of $P_{\rm mean}=9.4859\pm0.0002\,{\rm d}$ and an absolute period difference of $0.0048\pm0.0005~{\rm d}$. The long-to-short period ratio is $\Pi=P_{\rm long}/P_{\rm short}=1.00051\pm0.00004$. The phase separation between the two transiting planet candidates is $174.96\pm0.07^\circ$, placing the system close to opposition rather than near the classical L4/L5 longitudes. We therefore classify the observed geometry as horseshoe-like in the context of a 1:1 resonance. This geometry is shown in Fig.~\ref{fig:coorbital_geometry}. The main co-orbital metrics are summarized in Table~\ref{tab:coorbital_summary}.

Using the \texttt{SPRIGHT} planetary masses ($M_{\rm b}=10.13\,M_\oplus$ and $M_{\rm c}=11.69\,M_\oplus$), the total planet-to-star mass ratio is $\mu=8.60\times10^{-5}$. This is far below the Gascheau-Routh mass-sum limit of $1/27$. In contrast, if the two signals were interpreted as an ordinary pair of adjacent non-resonant planets, their mutual-Hill separation would be only $\Delta=0.0111$, far below the standard non-resonant stability threshold $2\sqrt{3}$. Thus, if both signals are planetary and orbit the target star, an ordinary adjacent-planet interpretation is dynamically implausible without a special resonant configuration.

\begin{table*}
    \centering
    \caption{Summary of the co-orbital geometry and mass-dependent dynamical tests for EPIC~212700926.}
    \label{tab:coorbital_summary}
        \begin{tabular}{lr}
        \hline
        Quantity & \multicolumn{1}{r}{Value} \\
        \hline
        $P_{\rm mean}$ [d] & $9.4859\pm0.0002$ \\
        $|P_{\rm b}-P_{\rm c}|$ [d] & $0.0048\pm0.0005$ \\
        $\Pi$ & $1.00051\pm0.00004$ \\
        Phase separation [deg] & $174.96\pm0.07$ \\
        Geometry class & Near-opposition / horseshoe-like \\
        \hline
        $\mu=(M_{\rm b}+M_{\rm c})/M_\star$ & $8.6029\times10^{-5}$ \\
        $\log_{10}\mu$ & $-4.0654$ \\
        Gascheau mass-margin factor & $430.52$ \\
        Non-coorbital mutual-Hill separation & $0.01110$ \\
        Minimum horseshoe separation [$R_{\rm H,m}$] & $13.345$ \\
        \hline
        $K_{\rm b}$ [m\,s$^{-1}$] & $3.67$ \\
        $K_{\rm c}$ [m\,s$^{-1}$] & $4.23$ \\
        $K_{\rm net}$ at observed separation [m\,s$^{-1}$] & $0.66$ \\
        Expected $\alpha$ at observed separation & $0.101$ \\
        \hline
    \end{tabular}
\end{table*}

\begin{figure*}
    \centering
    \includegraphics[width=0.75\textwidth]{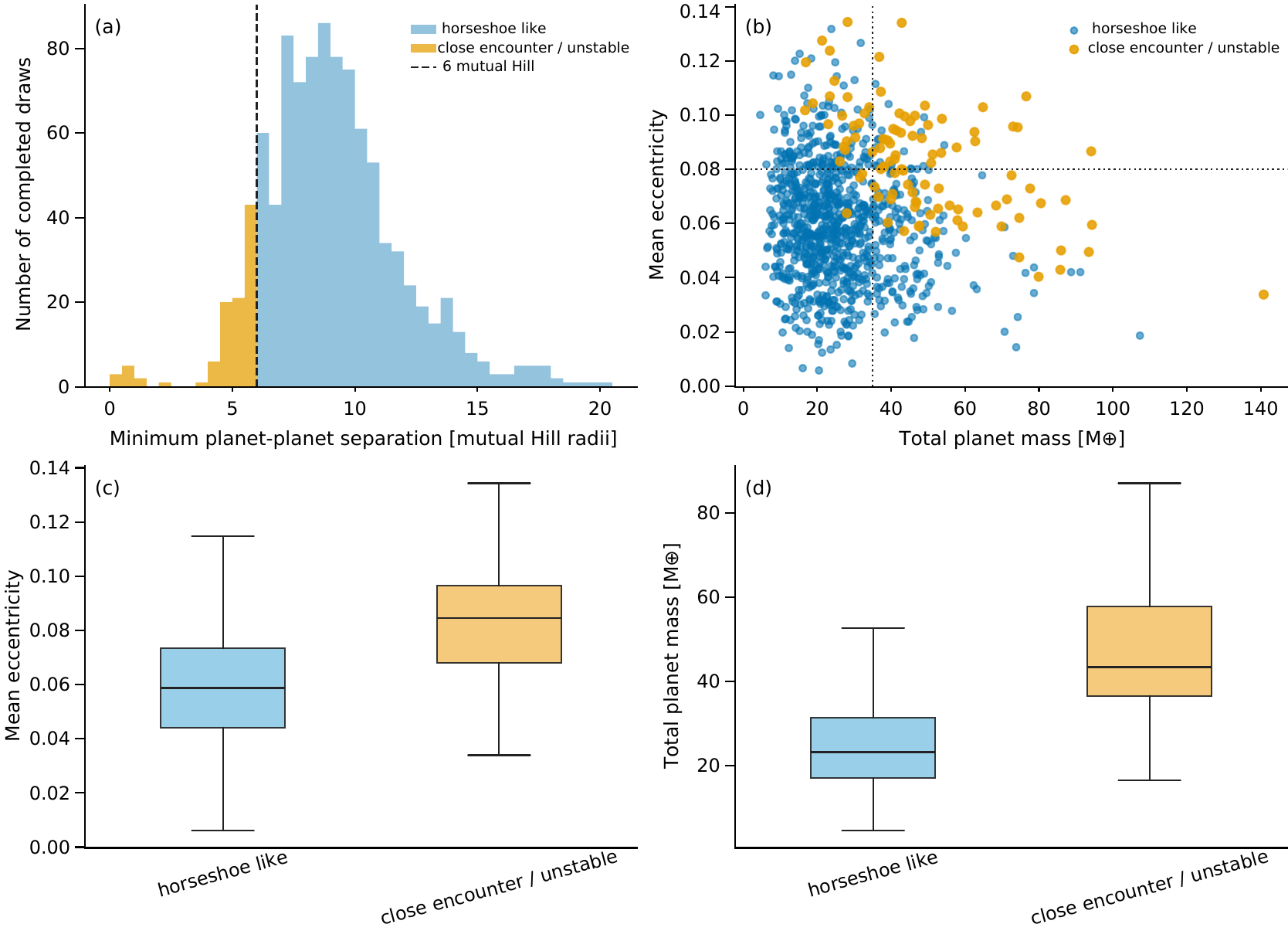}
    \caption{Co-orbital consistency test for the near-opposition 1:1 interpretation of EPIC~212700926. The figure summarizes 1000 posterior-conditioned realizations initialized on the observed horseshoe-like branch and integrated for $10^4$ mean orbits. Panel (a) shows the distribution of the minimum planet-planet separation in mutual-Hill units, with the adopted $6\,R_{\rm H,m}$ close-encounter threshold marked by the vertical dashed line. Panel (b) shows the sampled mean eccentricity as a function of total planet mass with close-encounter/unstable (orange dots) and horseshoe (blue dots) outcomes. Panels (c) and (d) compare the marginal distributions of mean eccentricity and total planet mass for the horseshoe and close-encounter/unstable subsets.
    }
    \label{fig:coorbital_consistency_test}
\end{figure*}

The near-opposition co-orbital consistency test described in Section~\ref{subsec:co_method_hill_gascheau} was used to test whether the observed near-opposition architecture remains dynamically coherent. We ran 1,000 realizations of which $\sim90\%$ remained horseshoe-like over the $10^4$-orbit integration, while the remaining $\sim10\%$ reached the close-encounter or unstable classification. The median minimum planet-planet separation is $8.86\,R_{\rm H,m}$. The majority of co-orbital-conditioned realizations remain safely above the threshold of $6\,R_{\rm H,m}$. As shown in Fig.~\ref{fig:coorbital_consistency_test} the unstable cases are not randomly distributed across the set of realizations. They are preferentially associated with larger total planet masses and higher eccentricities, where the horseshoe branch is driven toward the mutual-Hill encounter boundary.

\begin{figure}
    \centering
    \includegraphics[width=0.5\textwidth]{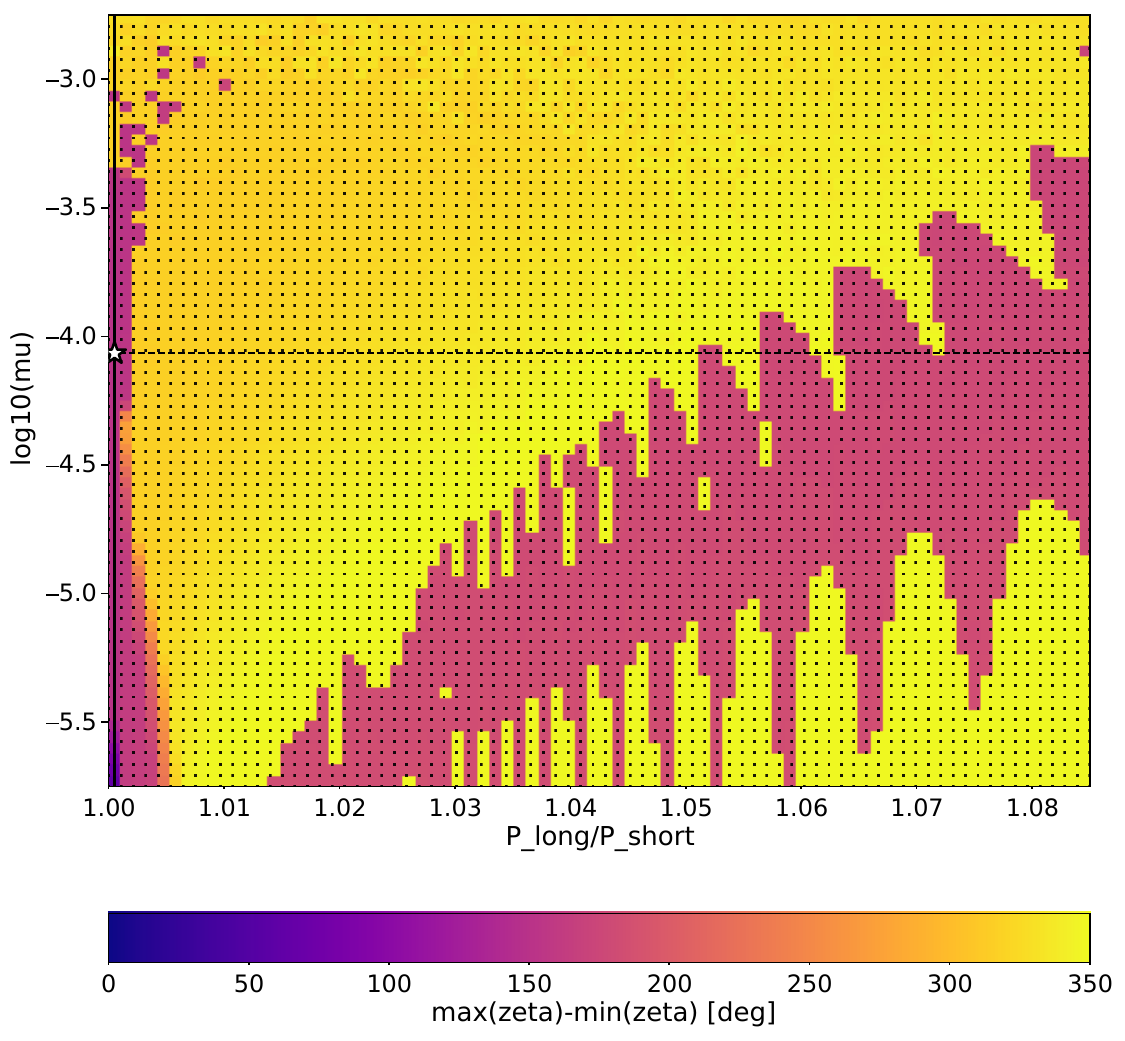}
    \caption{
    Numerical stability map as a function of $\Pi$ and $\log_{10}\mu$, with $\mu=(M_{\rm b}+M_{\rm c})/M_\star$, for circular coplanar three-body integrations in the vicinity of the 1:1 resonance. Each black dot marks an integrated grid point. The colour code gives the resonant-angle excursion, $\Delta\zeta=\max(\zeta)-\min(\zeta)$, in degrees: dark colours correspond to small-amplitude libration, while yellow colours indicate large-amplitude libration or near-circulating or horseshoe-like motion. The white star marks EPIC~212700926 at the MCMC-derived period ratio and mass ratio. The candidate pair lies close to the 1:1 resonance in a region compatible with large-amplitude co-orbital motion over the adopted integration baseline.
    }
    \label{fig:leleu_stability_map}
\end{figure}

Using the procedure described in Section~\ref{subsec:co_method_stability_map}, we compute a numerical stability map of the planar circular three-body problem in the vicinity of the 1:1 mean-motion resonance for EPIC~212700926. We integrate a grid of initial conditions spanning period ratio and total planet-to-star mass ratio, $\mu=(M_{\rm b}+M_{\rm c})/M_\star$. The location of EPIC~212700926 in the stability map falls within the region of 1:1 phase space compatible with stable or long-lived co-orbital motion over the integration baseline (Fig.~\ref{fig:leleu_stability_map}).

\begin{figure*}
    \centering
    \includegraphics[width=0.7\textwidth]{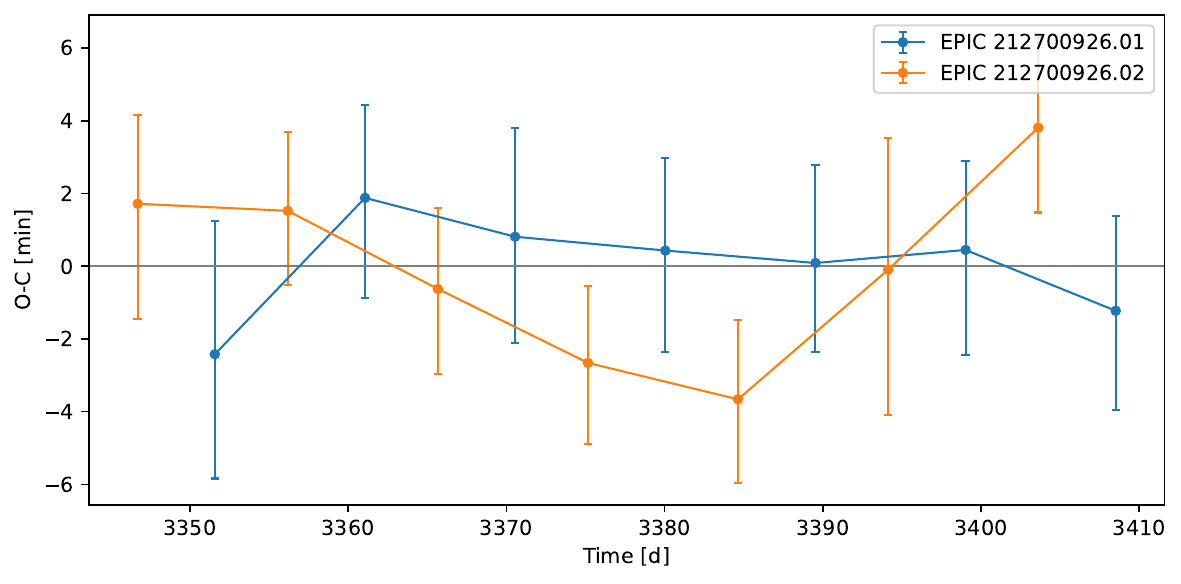}
    \caption{Observed O-C residuals for EPIC~212700926.01 and EPIC~212700926.02 measured relative to fitted linear ephemerides. The points show the individually fitted mid-transit times. The asymmetric error bars show the 16th and 84th percentiles.
    }
    \label{fig:observed_oc}
\end{figure*}

The individually measured \ktwo transit times are consistent with separate linear ephemerides for the two candidates (Fig.~\ref{fig:observed_oc}). After removing the best-fitting period and reference epoch for each candidate, the observed O-C residuals have RMS values of $1.31$ and $2.41$ min for EPIC~212700926.01 and EPIC~212700926.02, respectively. The corresponding peak-to-peak ranges are $4.30$ and $7.47$ min, while the median uncertainties are $2.67$ and $2.28$ min, respectively. No individual residual exceeds $2\sigma$, and no significant curvature or resolved anti-correlated timing pattern is detected over the \ktwo baseline. The discovery data therefore provide no significant observational TTV detection. This null short-baseline result does not disfavor the co-orbital interpretation, because only seven transits per candidate are available.

\begin{figure*}
    \centering
    \includegraphics[width=0.7\textwidth]{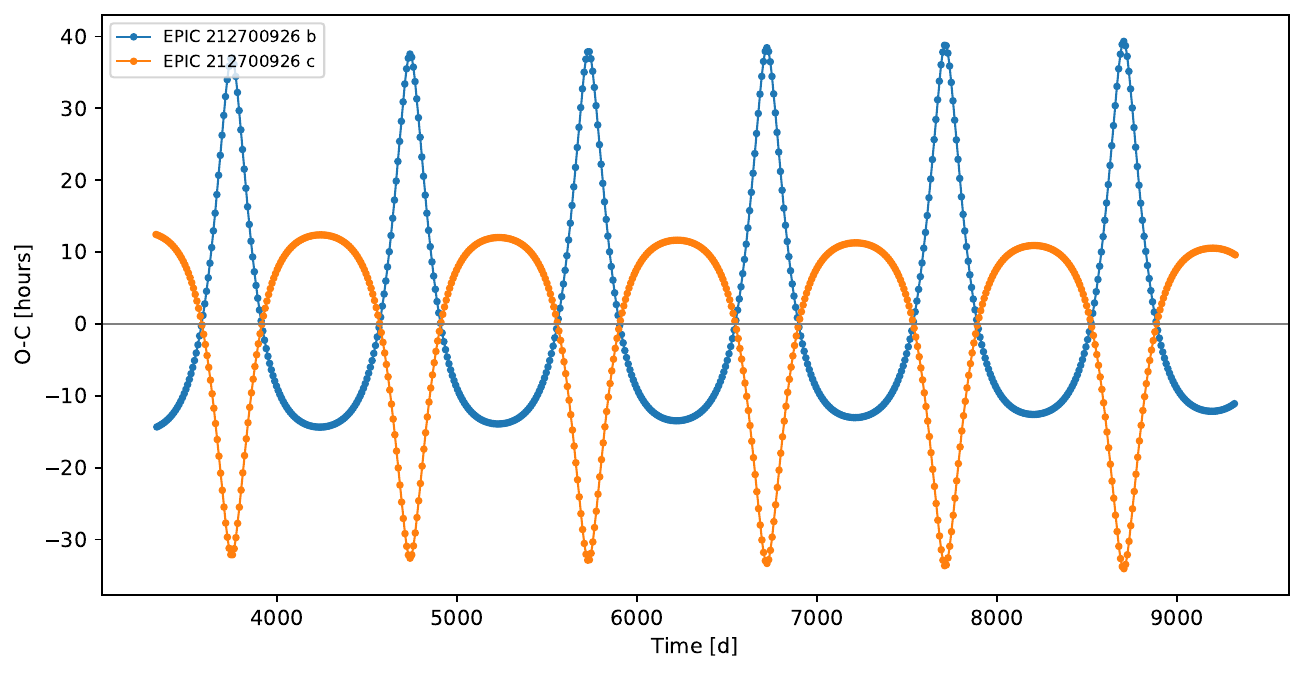}
    \caption{
    \texttt{TTVFast} simulated O-C forecast for the representative near-opposition co-orbital configuration of EPIC~212700926.01 (blue dots) and EPIC~212700926.02 (orange dots). The residuals are measured relative to fitted linear ephemerides of the simulated transit sequences. The integration predicts large anti-correlated timing excursions over multi-year baselines; these curves are dynamical forecasts for follow-up planning and are not observed \ktwo TTV detections.
    }
    \label{fig:ttvfast_oc}
\end{figure*}

The representative \texttt{TTVFast} integration predicts large, anti-correlated timing excursions for the two candidates over a 6000-day window (Fig.~\ref{fig:ttvfast_oc}). Relative to linear ephemerides fitted over the complete simulated baseline, the O-C peak-to-peak amplitudes are $3219.2$ and $2789.3$~min for EPIC~212700926.01 and EPIC~212700926.02, respectively. These long-baseline curves are dynamical forecasts and are not observed \ktwo TTV detections. Over the simulated \ktwo window, locally fitted linear ephemerides were removed from the same epochs used in the observational analysis. The resulting simulated short-window O-C residuals have RMS values of $2.17$ and $1.80$~min and peak-to-peak ranges of $5.74$ and $4.75$~min for EPIC~212700926.01 and EPIC~212700926.02, respectively. These values are comparable to the observed RMS values of $1.31$ and $2.41$~min and to the median event-level timing uncertainties of $2.67$ and $2.28$~min. The representative configuration therefore predicts short-window timing variations that remain consistent with the absence of a significant TTV detection in the \ktwo data.

Using transit durations of \(121.8^{+3.0}_{-2.8}\) and \(110.0^{+2.7}_{-2.3}\)~min, the simulated short-window coherence proxies are \(\eta_{\rm coh}=0.983\) and \(0.984\), respectively. Over the full 6000-day forecast, these values decrease to \(0.085\) and \(0.105\). This illustrates why a co-orbital configuration can appear nearly periodic over a short discovery baseline while becoming strongly non-periodic over longer timescales.

\begin{figure}
    \centering
    \includegraphics[width=0.5\textwidth]{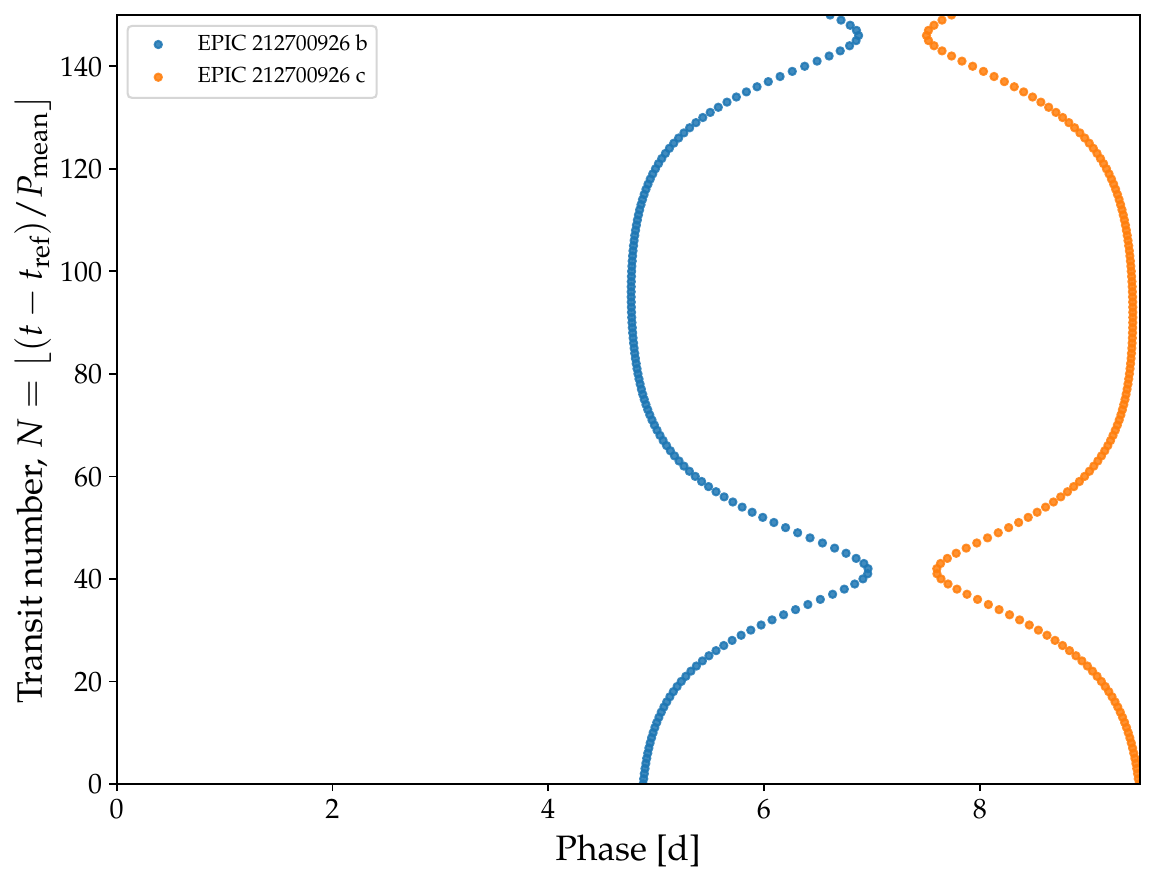}
    \caption{
    River diagram constructed from the \texttt{TTVFast} simulated transit times for the co-orbital configuration of EPIC~212700926.01 (blue dots) and EPIC~212700926.02 (orange dots). The simulated transit times are folded on the mean co-orbital period, $P_{\rm mean}$, and plotted as common-period folded time, $\Delta t_{\rm fold}$, versus transit epoch.}
    \label{fig:river_diagram}
\end{figure}

We further visualize the simulated timing evolution of EPIC~212700926.01 and EPIC~212700926.02 using a river diagram constructed from the \texttt{TTVFast} transit times. As can be seen in Fig.~\ref{fig:river_diagram}, they trace curved timing tracks rather than remaining fixed at a constant folded phase of strictly periodic signals.

\begin{figure*}
    \centering
    \includegraphics[width=0.8\textwidth]{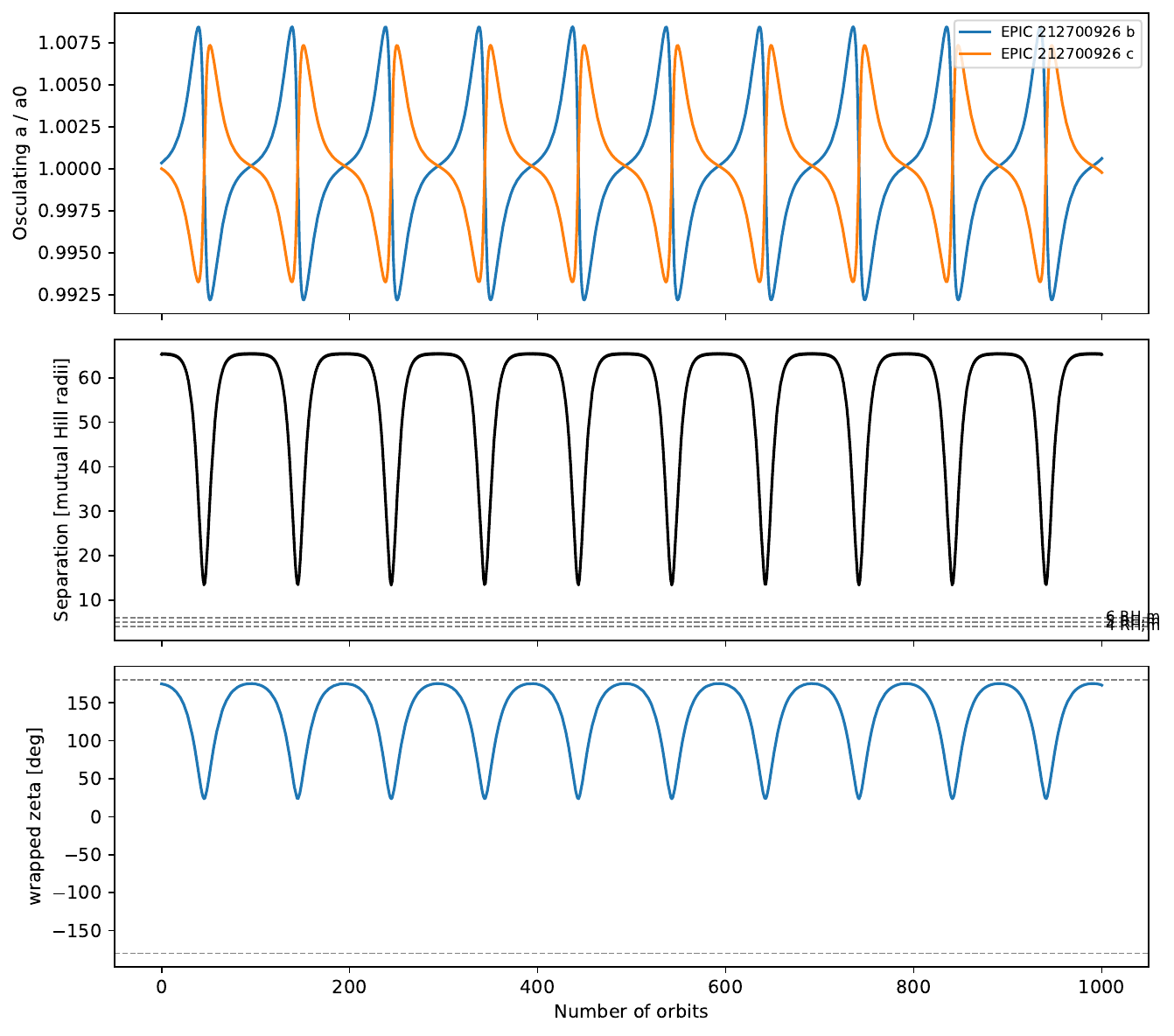}
    \caption{Representative horseshoe encounter and semimajor-axis swap diagnostic for the EPIC~212700926 co-orbital interpretation. The figure shows the osculating semimajor axes (top panel), the planet-planet separation in mutual-Hill units (middle panel), and the wrapped resonant angle over the test integration (bottom panel). The two bodies undergo 20 semimajor-axis ordering swaps, as expected for a horseshoe-like trajectory, while maintaining a minimum separation of $13.35$ mutual Hill radii.}
    \label{fig:horseshoe_swap}
\end{figure*}

The dedicated horseshoe encounter and orbital-swap test show that the minimum planet-planet separation is $13.35$ mutual Hill radii, and the semimajor-axis of the planets swap 20 times over the test integration. The minimum separation is well above the adopted close-encounter caution scale, while the repeated swaps are characteristic of a horseshoe-like configuration (see Fig.~\ref{fig:horseshoe_swap}).

The synthetic RV forecast predicts individual circular-Keplerian semi-amplitudes of $K_{\rm b}=3.67\,{\rm m\,s^{-1}}$ and $K_{\rm c}=4.23\,{\rm m\,s^{-1}}$. Because the two candidates are nearly in opposition and have comparable masses, the amplitude of the combined RV signal at the observed orbital phase is strongly suppressed, only $0.663\,{\rm m\,s^{-1}}$, much smaller than the sum of the individual semi-amplitudes. The corresponding synthetic $\alpha$-test forecast gives $\alpha=0.101$ at the observed orbital phase, compared with $\alpha\simeq\pm0.999$ for L4/L5 configurations with the same mass ratio. As $\alpha$ scales approximately as $\sin\zeta$, the current near-opposition geometry corresponds to a phase of reduced sensitivity, and substantially larger $\alpha$ values may occur at other phases of the horseshoe cycle.

Taken together, the co-orbital tests show that the two signals have the timing geometry expected for a near-opposition 1:1 configuration, satisfy the classical co-orbital mass-sum sanity check by a large margin, and lie in a region of the numerical 1:1 phase-space map compatible with horseshoe-like libration. At the same time, these tests establish dynamical plausibility and falsifiable follow-up predictions rather than confirming the planetary or co-orbital nature of the system. The final interpretation therefore remains that EPIC~212700926 hosts two strong transit-like signals consistent with a near-opposition horseshoe-like co-orbital configuration.

\section{Summary and Conclusion}
\label{sec:summary_conclusion}

We report the discovery of EPIC~212700926 as an unusual \ktwo system featuring two transit-like signals with very close orbital periods and a phase separation close to opposition. The two candidates, EPIC~212700926.01 and EPIC~212700926.02, are independently detected in the \tfaw-corrected light curve with high significance both by \tls and \texttt{CETRA}. The final MCMC ephemerides give $P_{\rm b}=9.4883\pm0.0003$~d and $P_{\rm c}=9.4835\pm0.0002$~d, with a period difference of only $4.8\times10^{-3}$~d ($\sim7$~min). The two transiting signals are separated by $\simeq174.96^\circ$ in phase, placing the system close to opposition rather than near the L4/L5 tadpole configuration. This orbital architecture motivates a dedicated interpretation in the framework of a possible near-opposition, horseshoe-like 1:1 co-orbital configuration.

The MCMC-fitted planetary radii are $R_{\rm p,b}=2.8933^{+0.1147}_{-0.1167}\,R_\oplus$ and $R_{\rm p,c}=3.2528^{+0.1194}_{-0.1230}\,R_\oplus$ and the computed \texttt{SPRIGHT} masses are $M_{\rm b}=10.13\,M_\oplus$ and $M_{\rm c}=11.69\,M_\oplus$. Using these masses and the fitted radii give bulk densities and escape velocities of $\rho_{\rm p,b}=2.31^{+0.30}_{-0.25}\,{\rm g\,cm^{-3}}$, $v_{\rm esc,b}\simeq20.9\,{\rm km\,s^{-1}}$ and $\rho_{\rm p,c}=1.87^{+0.23}_{-0.19}\,{\rm g\,cm^{-3}}$, $v_{\rm esc,c}\simeq21.2\,{\rm km\,s^{-1}}$, respectively. Using the fitted semi-major axes, $a_{\rm b}=0.0791^{+0.0034}_{-0.0035}$~AU and $a_{\rm c}=0.0799\pm0.0033$~AU, and assuming a bolometric albedo $A_{\rm B}=0.3$, the incident fluxes are $47.1$ and $46.2\,S_\oplus$, and the equilibrium temperatures are $T_{\rm eq}\simeq668$ and $664$~K, respectively. These densities are below those expected for purely rocky planets of comparable size and are therefore more consistent with volatile-rich sub-Neptunes, either with low-mass H/He envelopes or with substantial water/volatile fractions \citep{Zeng2019}.

EPIC~212700926 is particularly interesting in the co-orbital context because the two candidates are comparable in size and inferred mass and are observed close to opposition. This geometry is more naturally associated with a horseshoe-like or large-libration trajectory than with a small-amplitude Trojan confined near L4/L5 \citep{Dermott1981,Murray1999,Nauenberg2002,Robutel2013,Niederman2020}. If the two signals are planetary, the system would therefore probe a regime complementary to classical exotrojan searches, which typically focus on low-SNR L4/L5 companions to known transiting planets \citep{Leleu2017,LilloBox2018a,LilloBox2018b,Balsalobre-Ruza2024}

The comparable-mass nature of the candidate pair also makes the formation pathway non-trivial. Co-orbital planets can arise during planet-disc evolution, with hydrodynamical and N-body simulations producing tadpole and horseshoe co-orbital configurations during the migration, scattering, and damping of multiple embedded protoplanets \citep{Cresswell2006,Cresswell2009}. In-situ growth or concentration of planetesimals near Lagrange points provides another possible route for Trojan-like planets in some disc models \citep{Beauge2007,Lyra2009}, while dissipative disc evolution can modify the libration amplitude and drive systems toward horseshoe motion or resonance escape \citep{Leleu2019b}. Idealized dynamical studies also show that comparable- or equal-mass planets can occupy long-lived 1:1 configurations, including horseshoe-type orbits \citep{Laughlin2002}, and recent N-body experiments have shown that equal-mass horseshoe architectures can remain stable over long timescales \citep{Raymond2023a}. Late-stage dynamical assembly provides an additional possible route, since compact super-Earth formation simulations can produce a small fraction of co-orbital pairs in horseshoe or tadpole configurations \citep{Poon2020}. The tentative detection of dust near the L5 region of PDS~70~b further illustrates that co-orbital material may accumulate during the planet-formation stage \citep{Balsalobre-Ruza2023,Balsalobre-Ruza2026}. However, hydrodynamical simulations predict that similar-mass co-orbitals can be disrupted during gas-driven migration when one or both planets are near the critical mass needed to open a gap in the gaseous disc \citep{Pierens2014}. This mechanism is most directly associated with embedded Trojan-like configurations near the mutual L4/L5 geometry, whereas EPIC~212700926 is a high-amplitude horseshoe-like candidate.

The methodology described in Section~\ref{subsec:methods_vetting_target} supports that both EPIC~212700926 detections are coherent transit-like signals. Both candidates pass the ephemeris-specific null-depth tests, their MCMC-inferred stellar densities are mutually consistent and close to the adopted catalogued values, the aperture-depth grid recovers both events across the relevant apertures, and the centroid analysis finds no significant external offset. External vetters do not permit full statistical validation of the system, primarily because EPIC~212700926.01 remains the limiting candidate and because automated vetters are optimized for more conventional single-planet or multi-planet architectures \citep{Giacalone2020,Giacalone2021,Lissauer2011,Zink2020,Zink2021,Dallas2024}.
Nevertheless, the false-positive scenario analysis strongly disfavours all tested full-baseline alternatives to the co-orbital interpretation. The least-disfavoured viable false-positive is the hybrid configuration in which EPIC~212700926.01 is modelled as a planetary transit and EPIC~212700926.02 as a diluted blended EB, but even this model remains worse than the two-signal transit reference by $\Delta \mathrm{BIC}_{\rm MCMC}=+390.1$. The next-best full-baseline alternative is the static hierarchical hybrid model, which is also disfavoured (\(\Delta\mathrm{BIC}_{\rm MCMC}=+635.3\)) and requires the bound inner binary to contribute approximately \(6.1\%\) of the total light, producing additional tension with the apparently single-star LAMOST spectrum. The pure hierarchical-triple and apsidal hierarchical-triple solutions return much poorer fits, with $\Delta \mathrm{BIC}_{\rm MCMC}=+1675.3$ and $+979.0$, respectively.

In addition, as seen in Section~\ref{subsec:co_method_hill_gascheau}, if both signals are planetary and orbit EPIC~212700926, the ordinary adjacent non-resonant interpretation is dynamically implausible. The inferred mutual-Hill separation is only $\Delta\simeq0.011$, far below the usual low-eccentricity Hill-stability scale for adjacent planets \citep{Gladman1993}. The co-orbital interpretation provides a physically motivated solution. The adopted \texttt{SPRIGHT} mass scale satisfies the classical Gascheau-Routh mass-sum stability criterion by a large margin, with $\mu\simeq8.6\times10^{-5}$ \citep{Gascheau1843,Murray1999}. \citet{Raymond2023a,Raymond2023b} demonstrated numerically that multiple Earth-mass planets of equal-mass can share a single orbit in long-lived horseshoe constellations. Our near-opposition co-orbital consistency test shows that under physically motivated perturbations around the inferred system, the majority of EPIC~212700926-like realizations remain on a horseshoe-like 1:1 trajectory, while unstable realizations occur preferentially for larger total masses and higher eccentricities. In addition, \citet{Laughlin2002} showed that equal-mass co-orbital planets can occupy long-lived horseshoe configurations for sufficiently small total mass ratios, finding stable equal-mass horseshoe solutions for $\mu=\lesssim4\times10^{-4}$, allowing a pair of Saturn-mass planets co-orbiting around a Sun-like star. Our estimated $\mu$ value for EPIC~212700926 lies below this stability threshold. 

Numerical 1:1-resonance tests (see Sections~\ref{subsec:co_method_stability_map} and \ref{subsec:co_method_ttv_horseshoe_tests}) place the observed period ratio and mass scale in a region consistent with horseshoe-like or large-libration behaviour. A representative horseshoe integration shows repeated semimajor-axis swaps and a minimum planet-planet separation of $\simeq13.35$ mutual Hill radii, comfortably above the close-encounter caution scale. These results do not prove long-term stability across the full posterior, but they show that the observed near-opposition geometry is dynamically plausible in a 1:1-resonant context.

\texttt{TTVFast} integrations provide a forecast of the co-orbital hypothesis \citep{Deck2014}. The available \eve light curve contains only seven transits per candidate and samples a short, nearly linear part of the predicted timing evolution. After fitting separate linear ephemerides, the O-C residuals have RMS values of $1.31$ and $2.41$ min for EPIC~212700926.01 and EPIC~212700926.02, respectively, and no individual residual exceeds $2\sigma$. We therefore cannot claim an observed TTV detection. Applying the same procedure to the corresponding seven epochs extracted from the full \texttt{TTVFast} integration gives simulated RMS residuals of $2.17$ and $1.80$~min. Over the full simulated baseline, the fitted O-C curves develop large, coherent timing excursions, and the simulated river diagram displays complementary curved transit tracks. Such behaviour is expected for co-orbital planets, especially in horseshoe configurations, and motivates TTV-aware recovery and follow-up methods \citep{Ford2007,Haghighipour2013,Vokrouhlicky2014,Raymond2023a,Leleu2021b,Leleu2022}.

The expected radial-velocity behaviour is also geometry-dependent. In L4/L5 exotrojan searches, transit-informed RV analysis and the $\alpha$ test can provide a powerful diagnostic of co-orbital mass imbalances \citep{Leleu2017,LilloBox2018a,LilloBox2018b,Balsalobre-Ruza2024}. EPIC~212700926 is different because the two candidates are observed close to opposition. The synthetic RV forecast predicts individual circular semi-amplitudes of $\sim4~{\rm m\,s^{-1}}$, but a much smaller net signal (of $0.663~{\rm m\,s^{-1}}$) because the two components are nearly anti-phased. The corresponding $\alpha$ signal is also expected to be weak, with the observed near-opposition geometry giving $\alpha\simeq0.10$. Therefore, a future weak or ambiguous RV/$\alpha$ result would not by itself rule out the existence of the two planetary candidates or the co-orbital interpretation; it would be a natural consequence if the observations were taken at the epoch of the near-opposition geometry.

Some limitations must be considered when interpreting the proposed co-orbital scenario. The system is based on a short \ktwo baseline that limits the observed TTVs or river diagram analyses. The candidate masses are inferred from a probabilistic mass-radius relation rather than measured dynamically. Some astrophysical false positives remain plausible such as a planet plus an unresolved or background EB, a hierarchical triple or bound companion, a highly diluted blended EB, or an eccentric EB geometry or a more complex architecture outside the tested \texttt{PHOEBE} scenarios. However, these scenarios are disfavoured by the apparently single K-star \texttt{LAMOST} spectrum, the Robo-AO-2 contrast curve, and the rest of the studied vetting tests.

EPIC~212700926 contains two compelling transit-like signals whose timing geometry, vetting results, and dynamical tests are consistent with a near-opposition, horseshoe-like 1:1 co-orbital candidate architecture. Although the system is not formally validated, it remains the first robust co-orbital candidate in a horseshoe orbit. Future high-precision transit photometry should test for coherent, anti-correlated timing drift relative to the current linear ephemerides, while longer photometric baselines should distinguish between the predicted co-orbital timing structure and strictly linear ephemerides \citep{Ford2007,Vokrouhlicky2014,Leleu2021b,Leleu2022}. Future high-angular-resolution imaging, Gaia astrometric monitoring, high-resolution spectroscopy, and targeted RV observations will be essential to distinguish between a genuine co-orbital planetary architecture and the remaining blended-source, EB, or systematic alternatives.

\section*{Acknowledgements}

This research has made use of the NASA Exoplanet Archive, which is operated by the California Institute of Technology, under contract with the National Aeronautics and Space Administration under the Exoplanet Exploration Program. This work made use of NASA ADS Bibliographic Services. This research has made use of \texttt{Aladin} sky atlas developed at CDS, Strasbourg Observatory, France. This work has made use of data from the European Space Agency (ESA) mission \gaia. DdS acknowledges funding support from RACAB. DdS and OF acknowledge the support by the Spanish Ministerio de Ciencia e Innovaci\'{o}n
(MICINN) through the grants programme Unidad de Excelencia María de Maeztu award to the ICCUB (CEX2024001451-M). This work was supported by the State Agency for Research of the Spanish Ministry for Science and Innovation under grants PID2022-136828NB-C41/MCIN and PID2022-138172NB-C43/MCIN. The Robo-AO-2 system is supported by the National Science Foundation under Grant Nos. AST-1712014 and AST-2509941, the State of Hawaii Capital Improvement Projects, the Mt. Cuba Astronomical Foundation, and by a gift from the Lumb Family.

\section*{Data Availability}

The data presented in this article will be shared on reasonable request to the corresponding author.



\bibliographystyle{mnras}
\bibliography{example} 




\appendix

\section{Ephemeris-specific null-depth statistics}
\label{app:null_depth_test}

 For each candidate, the transit window is shifted to a set of non-transit phases while preserving the same duration and local-baseline definition used for the true ephemeris. For the \(j\)-th shifted ephemeris, the apparent null depth is
\begin{equation}
    \hat{\delta}^{\rm null}_j =
    {\rm median}\left(f_i\,|\,i\in\mathcal{O}^{\rm null}_j\right)
    -
    {\rm median}\left(f_i\,|\,i\in\mathcal{I}^{\rm null}_j\right),
    \label{eq:null_depth}
\end{equation}
where \(\mathcal{I}^{\rm null}_j\) and \(\mathcal{O}^{\rm null}_j\) are the shifted in-transit and local out-of-transit windows.

The empirical false-alarm probability is defined as
\begin{equation}
    {\rm FAP}_{\rm null} =
    \frac{
    1+\sum_j
    \mathbf{1}
    \left(
    \hat{\delta}^{\rm null}_j
    \geq
    \hat{\delta}_{\rm true}
    \right)
    }
    {1+N_{\rm null}},
    \label{eq:null_fap}
\end{equation}
where \(N_{\rm null}\) is the number of valid shifted ephemerides. The addition of one count in both the numerator and denominator provides a finite-sample correction.

We also compute a robust null-depth significance,
\begin{equation}
    Z_{\rm null} =
    \frac{
    \hat{\delta}_{\rm true}
    -
    {\rm median}\left(\hat{\delta}^{\rm null}\right)
    }
    {
    \sigma_{\rm robust}
    \left(\hat{\delta}^{\rm null}\right)
    },
    \label{eq:null_z}
\end{equation}
where \(\sigma_{\rm robust}\) is estimated from the scatter of the shifted-depth distribution. Large positive values of \(Z_{\rm null}\), together with small values of \({\rm FAP}_{\rm null}\), indicate that the measured transit depth is unlikely to be produced by generic residual structure at unrelated phases.

\section{Transit-density formulae}
\label{app:transit_density_formulae}

For a circular orbit, the stellar density implied by a transit geometry is
\begin{equation}
\rho_{\star,{\rm tr}}
=
\frac{3\pi}{G P^2}
\left(\frac{a}{R_\star}\right)^3 ,
\end{equation}
or, in solar-density units,
\begin{equation}
\frac{\rho_{\star,{\rm tr}}}{\rho_\odot}
=
\frac{3\pi}{G P^2\rho_\odot}
\left(\frac{a}{R_\star}\right)^3 .
\end{equation}

Under the central-transit approximation, $b=0$ and $i=90^\circ$, the scaled
orbital distance can be estimated from the total transit duration $T_{14}$ as
\begin{equation}
\left(\frac{a}{R_\star}\right)_{\rm central}
\simeq
\frac{1+k}
{\sin\left(\pi T_{14}/P\right)},
\end{equation}
where $k=R_{\rm p}/R_\star$.

For the more general inclined circular orbit case,
\begin{equation}
b=
\frac{a}{R_\star}\cos i ,
\end{equation}
and the duration relation is
\begin{equation}
\sin^2\left(\frac{\pi T_{14}}{P}\right)
=
\frac{(1+k)^2-b^2}
{(a/R_\star)^2\sin^2 i}.
\end{equation}
Solving for $a/R_\star$ gives
\begin{equation}
\frac{a}{R_\star}
=
\frac{1+k}
{
\sqrt{
\sin^2 i\,\sin^2\left(\pi T_{14}/P\right)
+
\cos^2 i
}
}.
\end{equation}

\section{Architecture-specific false-positive scenarios and test statistics}
\label{app:architecture_eb_tests}

Our false-positive scenario comparison uses the Bayesian Information Criterion \citep{Schwarz1978},

\begin{equation}
{\rm BIC} = -2\ln\widehat{\mathcal{L}} + k\ln n,
\end{equation}

\noindent
where $\widehat{\mathcal{L}}$ is the maximized likelihood, $k$ is the number of fitted model parameters, and $n$ is the number of fitted cadences. For independent Gaussian photometric residuals $r_i=f_i-m_i$, the log-likelihood is

\begin{equation}
\ln\mathcal{L}
=
-\frac{1}{2}
\sum_{i=1}^{n}
\left[
\frac{r_i^2}{\sigma_i^2}
+
\ln\left(2\pi\sigma_i^2\right)
\right],
\end{equation}

\noindent
where $f_i$ and $m_i$ are the observed and model fluxes, respectively, and $\sigma_i$ is the adopted photometric uncertainty. Substituting equation~(C2) into equation~(C1) gives the expression implemented in our model comparison,

\begin{equation}
{\rm BIC}
=
\sum_{i=1}^{n}
\left[
\frac{(f_i-m_i)^2}{\sigma_i^2}
+
\ln\left(2\pi\sigma_i^2\right)
\right]
+
k\ln n.
\end{equation}

We compare each false-positive scenario with the corresponding two-independent-transit MCMC reference model through

\begin{equation}
\Delta{\rm BIC}_{\rm MCMC}
=
{\rm BIC}_{\rm scen}
-
{\rm BIC}_{\rm MCMC}.
\end{equation}

\noindent
Positive values of $\Delta{\rm BIC}_{\rm MCMC}$ therefore favour the two-transit MCMC model over the tested false-positive alternative.

The tested architecture-specific scenario families are as follows:

(i) Target-EB families assume that the catalogued target is one component of the eclipsing binary. The apsidal and misaligned variants extend the same target-host geometry by allowing apsidal precession or a misaligned eclipse geometry. In the spin-orbit-misaligned variants, the spin-axis orientations of the eclipsing components are allowed to be tilted relative to the orbital angular-momentum axis \citep{Horvat2018}. These models test whether the associated changes in stellar geometry and surface-brightness distribution can modify the sampled eclipse morphology sufficiently to reproduce the observations without invoking apsidal motion. We also retain the explicit non-physical control families, which relax the target-host mass-consistency and affine-scaling restrictions and are reported only as controls rather than as viable astrophysical solutions.

The pure-EB hypotheses are drawn from:

\begin{equation}
\begin{aligned}
\mathcal{H}_{\mathrm{EB}} = \bigl\{&
(P_{\mathrm{mean}}, T_{0,b}),\,
(P_{\mathrm{mean}}, T_{0,c}),\,
(2P_{\mathrm{mean}}, T_{0,b}),\,
(2P_{\mathrm{mean}}, T_{0,c}), \\
&
(P_b, T_{0,b}),\,
(P_c, T_{0,c}),\,
(2P_b, T_{0,b}),\,
(2P_c, T_{0,c})
\bigr\}.
\end{aligned}
\end{equation}

The doubled-period hypotheses test whether an apparent event sequence at period \(P_j\) could result from alternating primary and secondary eclipses of an EB with true orbital period \(2P_j\). This interpretation is relevant when the two eclipse families have sufficiently similar depths and occur approximately half an orbital cycle apart, causing a periodic transit search to recover the combined sequence at half the binary period. For pure target-host, blended, and hierarchical-triple EB families, a single EB is also required to reproduce both observed transit signals. For candidate \(j \in \{b,c\}\), we define

\begin{equation}
r_j =
\frac{\hat{\delta}_{\mathrm{model},j}}
{\hat{\delta}_{\mathrm{obs},j}},
\end{equation}

where \(\hat{\delta}_{\mathrm{obs},j}\) and \(\hat{\delta}_{\mathrm{model},j}\) are the observed and modelled windowed depths measured at the adopted candidate ephemeris. A pure-EB solution passes the two-transit depth requirement only if

\begin{equation}
r_j \ge f_{\mathrm{min}}
\qquad
\mathrm{for}\ j=b,c,
\end{equation}

with \(f_{\mathrm{min}}\) the adopted minimum recovered depth fraction.

(ii) For blended-EB families, the EB is a separate unresolved or background source diluted by the target flux. For a contaminating source with magnitude contrast \(\Delta m\) relative to the target, the contaminant-to-target flux ratio is

\begin{equation}
f_{\mathrm{cont}} = 10^{-0.4\Delta m},
\end{equation}

and the corresponding dilution factor is

\begin{equation}
D_{\mathrm{blend}} =
\frac{f_{\mathrm{cont}}}
{1+f_{\mathrm{cont}}}.
\end{equation}

An intrinsic EB eclipse depth \(\delta_{\mathrm{EB}}\) then produces an observed depth

\begin{equation}
\delta_{\mathrm{obs}} =
D_{\mathrm{blend}}\,\delta_{\mathrm{EB}},
\end{equation}

and the observed normalized light curve is approximated as

\begin{equation}
F_{\mathrm{blend}}(t) =
1-D_{\mathrm{blend}}
\left[1-F_{\mathrm{EB}}(t)\right]+c,
\end{equation}

where \(F_{\mathrm{EB}}(t)\) is the normalized intrinsic EB model and \(c\) is a constant flux offset.

(iii) Hybrid planet-plus-blended-EB families assign one signal to a planetary transit model on the target star and the other to a diluted EB. Both scenarios are tested, with candidate \(b\) treated as the target-star transit and candidate \(c\) as the blended EB, and vice versa. For the EB component, we test both \(P_{\mathrm{EB}}=P_j\) and \(P_{\mathrm{EB}}=2P_j\). The hybrid flux model is

\begin{equation}
F_{\mathrm{hyb}}(t) =
\left(1-D_{\mathrm{blend}}\right)F_{\mathrm{tr}}(t)
+D_{\mathrm{blend}}F_{\mathrm{EB}}(t)+c,
\end{equation}

where \(F_{\mathrm{tr}}(t)\) is the target-star transit component.

(iv) For hierarchical-triple families, the catalogued target is treated as the tertiary star while the inner unresolved pair supplies the eclipses. If \(F_1\) and \(F_2\) are the out-of-eclipse fluxes of the inner binary components and \(F_3\) is the target-star flux, the inner-binary dilution factor is

\begin{equation}
D_{\mathrm{hier}} =
\frac{F_1+F_2}
{F_1+F_2+F_3}.
\end{equation}

The pure hierarchical-triple flux is then

\begin{equation}
F_{\mathrm{hier}}(t) =
1-D_{\mathrm{hier}}
\left[1-F_{\mathrm{EB}}(t)\right]+c,
\end{equation}

while the hierarchical hybrid case becomes

\begin{equation}
F_{\mathrm{hier,hyb}}(t) =
\left(1-D_{\mathrm{hier}}\right)F_{\mathrm{tr}}(t)
+D_{\mathrm{hier}}F_{\mathrm{EB}}(t)+c.
\end{equation}

These families are additionally checked for hierarchical consistency, including the inner-binary flux ratios, stellar densities, and the dynamical plausibility of the bound triple configuration. For both the static and apsidal hierarchical tests, the tertiary-orbit search spans outer periods from approximately 50 to 5000~d, outer eccentricities up to 0.7, and multiple orbital inclinations, arguments of periastron, nodal orientations, and orbital phases. Trial configurations are additionally audited for hierarchical stability and for their predicted light-travel-time, radial-velocity, astrometric, and flux signatures. For the apsidal hierarchical models, the same trial outer orbit is also used to calculate the quadrupole-order third-body contribution, \(\dot{\omega}_3\). The tertiary orbit is therefore not selected solely to reproduce a desired apsidal rate.

(v) We also evaluate the split-host two-planet control scenario in which one candidate transits the target and the other transits an unresolved companion star. If the companion contributes a flux fraction

\begin{equation}
f_{\mathrm{comp}} =
\frac{F_{\mathrm{comp}}}
{F_{\mathrm{tar}}+F_{\mathrm{comp}}}
=
\frac{1}
{1+10^{0.4\Delta m}},
\end{equation}

the observed split-host light curve is approximated as

\begin{equation}
F_{\mathrm{split}}(t) =
\left(1-f_{\mathrm{comp}}\right)
F_{\mathrm{tr,tar}}(t)
+
f_{\mathrm{comp}}
F_{\mathrm{tr,comp}}(t)
+c,
\end{equation}

where \(F_{\mathrm{tr,tar}}(t)\) and \(F_{\mathrm{tr,comp}}(t)\) are the transit models for the target-hosted and companion-hosted planets, respectively.

A scenario is considered viable only if it returns a finite same-cadence BIC, passes the internal physical-sanity and stellar-consistency checks, reproduces the required observed depth, passes the relevant two-transit signal audit for pure-EB families, and is not rejected by the adopted imaging or spectroscopic constraints. The unrealistic target-host families and the split-host model are kept as explicit controls even when they fail these viability filters. For blended, hybrid, and split-host configurations, a contaminating source at angular separation \(\rho\) is considered excluded by the contrast curve when

\begin{equation}
\Delta m \le
\Delta m_{\mathrm{lim}}(\rho),
\end{equation}

where \(\Delta m_{\mathrm{lim}}(\rho)\) is the limiting detectable magnitude contrast. Sources inside the inner working angle, or bound hierarchical companions that remain unresolved, are therefore assessed primarily through their required flux contribution, transit morphology, dual-transit signal behaviour, and BIC relative to the two-signal transit reference.

For each apsidal scenario, the apsidal precession rate \(\dot{\omega}_{\mathrm{fit}}\) is fitted directly through the PHOEBE \texttt{dperdt} parameter in units of degrees per day. The PHOEBE system reference epoch is set to the median time of the modelled cadences, and the constrained anomalistic period is required to be finite and positive. After optimization, we construct an approximate physical apsidal-motion budget for the same fitted stellar and orbital parameters,

\begin{equation}
\begin{aligned}
\dot{\omega}_{\mathrm{phys}} ={}&
\dot{\omega}_{\mathrm{GR}}
+\dot{\omega}_{\mathrm{tide},1}
+\dot{\omega}_{\mathrm{tide},2} \\
&+\dot{\omega}_{\mathrm{rot},1}
+\dot{\omega}_{\mathrm{rot},2}
+\dot{\omega}_{3},
\end{aligned}
\end{equation}

where \(\dot{\omega}_{\mathrm{GR}}\) is the general-relativistic contribution, \(\dot{\omega}_{\mathrm{tide},1}\) and \(\dot{\omega}_{\mathrm{tide},2}\) are the leading-order tidal contributions, \(\dot{\omega}_{\mathrm{rot},1}\) and \(\dot{\omega}_{\mathrm{rot},2}\) are the rotational contributions, and \(\dot{\omega}_{3}\) is included only for hierarchical models containing an explicit outer perturber. The general-relativistic term is calculated from the fitted component masses, semimajor axis, eccentricity, and orbital period. The classical terms additionally use the fitted component radii, adopted apsidal-motion constants \(k_{2,1}=k_{2,2}=0.014\), approximately corresponding to the quadrupolar apsidal-motion constant of an \(n=3\) polytropic model \citep{Brooker1955}, and adopted rotation periods \(P_{\mathrm{rot},1}=P_{\mathrm{rot},2}=9.4866\)~d. The hierarchical third-body term is evaluated at quadrupole order from the fitted outer-companion mass, outer semimajor axis, outer eccentricity, and mutual inclination. This decomposition follows the standard treatment of apsidal motion in eccentric eclipsing binaries \citep{Gimenez1985,Claret1993,Dimoff2023}, while the possible contribution from an outer perturber is motivated by eclipse-timing analyses of hierarchical systems \citep{Borkovits2016,Thornton2026}.

We define the absolute discrepancy between the fitted precession magnitude and the calculated physical budget as

\begin{equation} \Delta\dot{\omega}_{\mathrm{unexpl}} = \left| \left|\dot{\omega}_{\mathrm{fit}}\right| -\dot{\omega}_{\mathrm{phys}} \right|. \end{equation}

and compare it with the adopted tolerance

\begin{equation}
\epsilon_{\dot{\omega}} =
\max\left[
0.005~\mathrm{deg\,d^{-1}},
0.50\left|\dot{\omega}_{\mathrm{fit}}\right|
\right].
\end{equation}
The value \(0.005~{\rm deg\,d^{-1}}\) is a minimum tolerance on the discrepancy between the fitted and calculated apsidal rates, not an upper limit on \(|\dot{\omega}_{\rm fit}|\). The optimization allows \(|\dot{\omega}_{\rm fit}|\leq0.20~{\rm deg\,d^{-1}}\).

An apsidal solution passes the physical-budget criterion when the absolute discrepancy between the fitted precession magnitude and the calculated physical contribution does not exceed \(\epsilon_{\dot{\omega}}\). A finite solution that fails this criterion retains its numerical fit and BIC as a diagnostic control but is excluded from the physically viable false-positive alternatives. Because the classical terms use adopted internal-structure and rotation parameters and the third-body contribution is a quadrupole-order approximation, this calculation is treated as a conservative physical plausibility audit rather than as a dedicated stellar-structure or secular-dynamics inference.


\bsp	
\label{lastpage}
\end{document}